%% file: main.tex
\documentclass[a4paper,fleqn]{cas-sc}

\usepackage[numbers]{natbib}  
\usepackage{float}

\RenewDocumentCommand\printorcid{}{}

\begin{document}
\let\WriteBookmarks\relax
\def\floatpagepagefraction{1}
\def\textpagefraction{.001}

\shorttitle{Technology nonlinearities in capacity expansion}
\shortauthors{Iannucci and Macdonald}

\title[mode=title]{The impact of technology nonlinearities on capacity expansion models and a tractable linear formulation}

\author[a,b]{Federica Iannucci}
\cormark[1]
\credit{Conceptualization, Methodology, Software, Validation, Formal analysis, Investigation, Writing - original draft, Visualization}

\author[b]{Ruaridh Macdonald}
\credit{Conceptualization, Methodology, Software, Resources, Writing - review \& editing, Supervision, Project administration}

\affiliation[a]{organization={Department of Information Technology and Electrical Engineering, ETH Z\"urich},
    addressline={Gloriastrasse 35},
    city={Z\"urich},
    postcode={8092},
    country={Switzerland}}

\affiliation[b]{organization={MIT Energy Initiative, Massachusetts Institute of Technology},
    addressline={50 Ames St},
    city={Cambridge},
    postcode={02142},
    state={MA},
    country={USA}}

\cortext[cor1]{Corresponding author: feder842@mit.edu}

\begin{abstract}
Capacity expansion models (CEMs) typically use linear technology representations to remain computationally tractable, neglecting nonlinear operating characteristics. We quantify how this simplification affects planning and dispatch decisions, examine interactions between technology representations, and present methods for including nonlinear detail while keeping the model a linear program. Our findings inform when and how to include nonlinear detail. In a greenfield ERCOT case study using MacroEnergy.jl, we represent part-load heat rates for natural gas generators with and without carbon capture, load-dependent electrolyzer efficiency, state-of-charge-dependent power of thermal energy storage, degradation and charge stress of lithium-ion batteries, and head-dependent hydropower. We introduce these nonlinearities individually and in combination across emissions caps, using binary-free linear inequalities for certain relationships. Nonlinear details change how the system provides flexible supply. Natural gas assets vary their output less and prefer shutdowns over operating at partial load, so storage provides more flexibility. Batteries are better suited to this role than thermal storage due to state-of-charge power limits. These changes increase total system cost by at most 2.9\% but they change investments substantially: battery capacity increases by up to 279\% and thermal storage capacity decreases by up to 63\%. The effect of a nonlinear detail depends on how other technologies are represented: battery energy capacity decreases by 21\% with the lithium-ion nonlinearity alone, increases by 37\% with the thermal storage nonlinearity alone, and increases by 28\% with both. Linear models may also overstate grid adequacy. Re-dispatching the linear model capacity mix under nonlinear constraints increased costs by 27.5\%.
\end{abstract}


\maketitle

\section{Introduction}
 
Capacity expansion models (CEMs) focus on long-term investment decisions, optimizing the type and amount of generation, storage, and conversion capacity required to meet future energy demand and system constraints \cite{levin_energy_2023, gacitua_comprehensive_2018}. By jointly representing investment and system operation, CEMs can be used to evaluate alternative future energy system configurations and technology investment pathways under different policy and economic scenarios.
 
As with any model, CEMs must balance computational tractability with fidelity. Recent studies have shown that planning robust power systems with high shares of renewable energy and storage can require decades of high resolution weather and demand data \cite{levin_high_2024, ruggles_planning_2024, hilbers_importance_2019}. Spatial resolution is also important for capturing transmission congestion and capacity limits \cite{glista_zonal_2027}. To keep these models tractable, CEMs use simplified representations of generation, storage, and conversion technologies \cite{gacitua_comprehensive_2018}. In particular, many formulations use linear relationships to describe technology operation and energy flows. Although nonlinear formulations provide a more physically realistic representation, they also increase model complexity and computational requirements \cite{ek_falth_trade-offs_2023}, particularly if they require integer or binary variables, or nonlinear constraints.
 
Examples of nonlinear characteristics that are usually linearized or ignored include part-load efficiency curves in thermal power plants \cite{ali_motamed_part-load_2024}, state-of-charge-dependent performance of storage technologies \cite{heo_effects_2024, maakestad_review_2026}, head-dependent generation in hydropower \cite{ek_falth_trade-offs_2023}, and load-dependent efficiency in electrolysis \cite{heo_decomposition_2025, bzovsky_modeling_2024}. Previous work has examined the impact of individual nonlinear representations in CEMs \cite{heo_effects_2024, ek_falth_trade-offs_2023, schofield_dynamic_2024, heo_decomposition_2025}, but there has not been a general assessment of how and why nonlinear characteristics change CEM results and whether these impacts add or cancel each other when combined. Answering these questions will help energy modelers decide when and which nonlinear operating characteristics to include in their CEMs and studies.
 
In this paper, we show that incorporating nonlinear operating characteristics into CEMs changes how they dispatch and invest in flexible technologies and that the combined effects of multiple nonlinearities are non-additive. We demonstrate this using an ERCOT case study with five nonlinear technologies: natural gas with and without carbon capture, electrolyzers, thermal energy storage, lithium-ion batteries and hydropower. We present tractable linear formulations for certain nonlinear characteristics of these technologies. We compare the effect of introducing the nonlinearities individually and in combination across multiple emissions caps, and compare them with a fully linear reference.

\section{Methods}\label{sec:methods}
 
\subsection{Framework and case study}
 
We carried out this work using MacroEnergy.jl \cite{macdonald_macroenergyjl_2025, macroenergy_v2-0}, an open-source multi-commodity CEM framework which optimizes investments and operations over one or more representative periods. MacroEnergy.jl describes technologies as assets with investment parameters, operating parameters, energy flows and constraints. We adapted the existing assets to include nonlinear operating characteristics, adding constraints and state variables where needed and leaving the overall optimization structure unchanged.
 
\begin{figure}[pos=H]
    \centering
    \includegraphics[width=\linewidth]{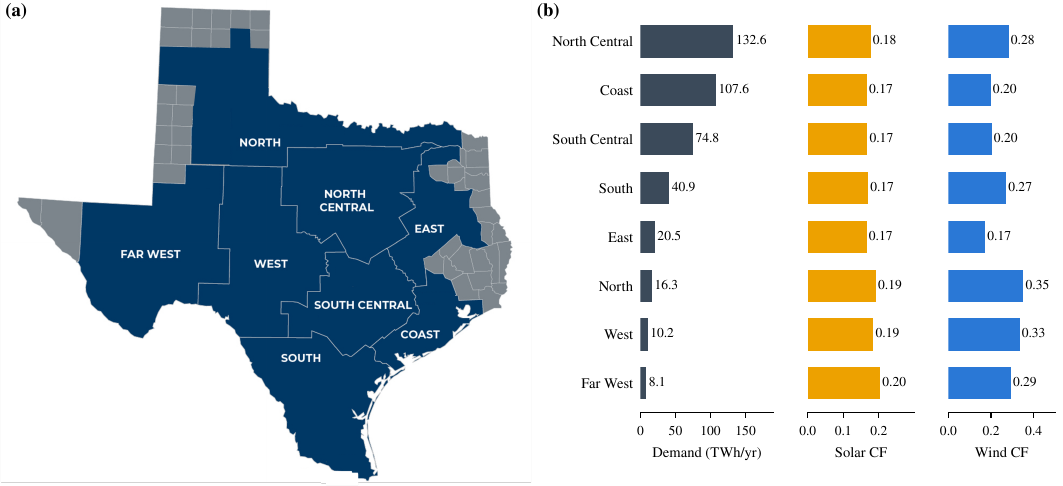}
    \caption{ERCOT case study. (a) The eight ERCOT weather zones used in the model. (b) Annual electricity demand in 2030 and mean annual solar PV and onshore wind capacity factors (CF) of each zone. Map lines delineate study areas and do not necessarily depict accepted national boundaries.}
\label{fig:ercot}
\end{figure}

The case study is a model of the Texas ERCOT grid in 2030, resolved into the eight ERCOT weather zones (Fig.~\ref{fig:ercot}a) connected by interzonal transmission and simulated at hourly resolution over one year. Demand and variable renewable availability for 2030 were taken from PyPSA-USA \cite{tehranchi_pypsa-usa_2026} (Fig.~\ref{fig:ercot}b), where they are derived from correlated weather data for 2018-2023 and aggregated to the zones (full case-study description in Appendix~\ref{app:ercot}). Transmission is aggregated to eight interzonal connections and cannot be expanded. The natural gas fleet comprises 165 existing units (64 combined-cycle, 60 combustion turbine, 26 steam turbine, 15 internal combustion engine), each with its own capacity, full-load heat rate, minimum-load fraction and startup fuel and cost. Unit commitment constraints are included with the commitment variables relaxed to continuous values, to keep the model a continuous linear program (LP).
 
We set the baseline emissions using a brownfield optimization of the existing grid, in which existing gas and nuclear units could be retired and new investment was limited to solar, wind, batteries and biomass. All other case study runs were greenfield optimizations under three CO$_2$ caps of 100\%, 75\% and 50\% of the baseline emissions. The greenfield system could additionally install hydrogen-producing electrolyzers, hydrogen storage, hydrogen turbines, natural gas with carbon capture and storage (NG-CCS) and thermal energy storage (TES). These runs also included exogenous hydrogen demand. All buildable technologies started from zero capacity, hydro capacity was fixed, and renewable deployment was limited by zone-specific potentials. The cost and efficiency parameters of all technologies are listed in Table~\ref{tab:tech_parameters} in the Appendix.

As this study was focused on investigating the impact of nonlinearities, as opposed to producing accurate forecasts of the ERCOT grid, two assumptions were introduced to make the nonlinear technologies more prominent on the grid. First, the emissions of natural gas fuel use are increased by 150~gCO$_2$/kWh to account for upstream emissions. This is applied equally to natural gas plants with and without CCS \cite{alvarez_assessment_2018, hersbach_flexible_2025}. Second, the investment cost of TES was reduced by 40\% to make its deployment more likely. 

\subsection{Technology nonlinearities}
 
We included five nonlinear assets in this study, summarized in Table~\ref{tab:techs}. In each case, the efficiency or maximum output are made to be functions of the current output, state (e.g., state-of-charge), or output history of the asset. For the Li-ion battery and TES, the maximum charge rate was also limited. The linear model assumes that the assets can always achieve their peak efficiency and maximum output, so considering these nonlinearities will reduce the performance of assets. The exception is the hydrogen electrolyzer. We assume the electrolyzer can operate up to 3 $\text{A/cm}^2$, which corresponds to its nameplate capacity. In the nonlinear formulation, its efficiency at various output levels is determined by the current density-voltage relationship, with peak efficiency at 1 $\text{A/cm}^2$ \cite{orella2020general, schmittinger2008review}. The linear formulation is assumed to always operate at this peak efficiency.

Incorporating nonlinear characteristics directly as nonlinear constraints and objective terms would make our full year, hourly resolution model intractable. Previous studies with nonlinear CEMs have shown their runtimes are orders of magnitude greater than LPs for models of this size \cite{heo_effects_2024, schofield_dynamic_2024, weng2027modeling, booth2026time}. Therefore, we found means of linearizing the nonlinear characteristics through changes of variables, first-order approximations, and inner approximations of nonlinear equality constraints (see Section~\ref{sec:multicut}). The last column of Table~\ref{tab:techs} describes the method used for each asset. The full formulations are given in Appendices~\ref{app:curves}-\ref{app:hydro}.

\begin{table}[pos=H]\centering
\caption{Technology nonlinearities: physical origin, what the linear model assumes, what we represent, and how it is linearized. The cost and efficiency parameters of the linear model, including the efficiency ranges across plants, are given in Table~\ref{tab:tech_parameters} in Appendix~\ref{app:ercot}.}\label{tab:techs}
\small
\renewcommand{\arraystretch}{1.35}
\begin{tabular}{@{}>{\raggedright\arraybackslash}p{2.1cm}>{\raggedright\arraybackslash}p{3.3cm}>{\raggedright\arraybackslash}p{2.9cm}>{\raggedright\arraybackslash}p{3.3cm}>{\raggedright\arraybackslash}p{2.9cm}@{}}
\toprule
Technology & Physical origin & Linear model assumes & We represent & Linearization \\
\midrule
Natural gas & Efficiency drops at part load (off-design operation, fixed losses) & Constant efficiency $\varepsilon=$ electricity/fuel & Load-dependent heat rate, highest at low load & Linear inequalities ($N=10$) on per-unit fuel curve \\
Electrolyzer & Efficiency varies with load & Constant efficiency: $\varepsilon=$ hydrogen/electricity & Convex specific electricity consumption vs.\ load & Linear inequalities ($N=24$) on per-unit curve \\
Thermal storage & Bed temperature difference drives power & Fixed rated power & Power limit as a function of state of charge & Linear inequalities ($N=12$) on per-unit capability curve \\
Li-ion battery & Calendar and cycling fade; charge-gradient build-up & Fixed capacity and charge power & Endogenous available capacity; charge stress lowering charge power & First-order approximation and new state variables \\
Hydro reservoir & Head falls as the reservoir is drawn down & Fixed turbine power & Discharge power linear in state of charge & First-order approximation of head dependence \\
\bottomrule
\end{tabular}
\end{table}

\subsection{Multicut approximation}\label{sec:multicut}
We limited our study to nonlinear characteristics which are defined by convex feasible regions. For these, we use a standard technique from convex optimization: the constraint $y = g(p)$ on a convex curve is replaced by an inner approximation of several linear inequalities imposed simultaneously, so that $y$ must lie above all of them, and therefore above their upper envelope. We refer to this technique as a multicut approximation, since several cuts are present in the model at once. We approximate the convex relationship $y=g(p)$ over $[b_0,b_N]$ by $N$ secants $y \ge m_n p + c_n$, $n=1,\dots,N$, with $m_n=\frac{g(b_n)-g(b_{n-1})}{b_n-b_{n-1}}$ and $c_n=g(b_{n-1})-m_n b_{n-1}$. No segment-selection binary is needed: all $N$ inequalities are imposed at once and the binding one is selected by the optimization itself, so the model remains a linear program. The secants lie above the convex curve between breakpoints, so the approximation is conservative, and the gap shrinks as $N$ grows. For a concave relationship that bounds a quantity from above, the inequality is reversed.

The formulation does not enforce $y=g(p)$. We used this approximation for relationships where objective function pressure would ensure that the approximation was tight. For example, the natural gas fuel and electrolyzer electricity consumption are bounded below by the linear constraints. Whenever lower fuel or electricity use has value, i.e., at positive prices, the optimizer will minimize $y$ and ensure $y=g(p)$. At zero or negative prices the objective pressure vanishes or reverses, and the solution may sit above the envelope while remaining feasible. However, at zero prices this does not affect the optimal objective result. Negative prices were not possible in our case study, but care must be taken when this method is applied. An additional secant constraint could be applied to recover the linear behavior under negative prices: $y \le m^* p + c^*$, where $m^* = \frac{g(b_N)-g(b_{0})}{b_N-b_{0}}$ and $c^* = g(b_{0})-m^* b_{0}$.

A piecewise-linear equality formulation would avoid this issue with non-positive prices by identifying the active segment with binary variables. However, this can significantly increase computational complexity. A study of nonlinear TES formulations in CEMs found that the piecewise-linear equality approach became slower than the original nonlinear formulation beyond a small number of segments \cite{heo_effects_2024}. We therefore use our binary-free approach wherever the structure of the relationship permits it. For the TES the curve is instead a capability limit, $P \le P_{\max}\,\varphi(S/E_{\max})$, so operating points are expected to lie on or below it, and the model need not push them onto it.
 
\begin{figure}[pos=H]\centering
\includegraphics[width=\linewidth]{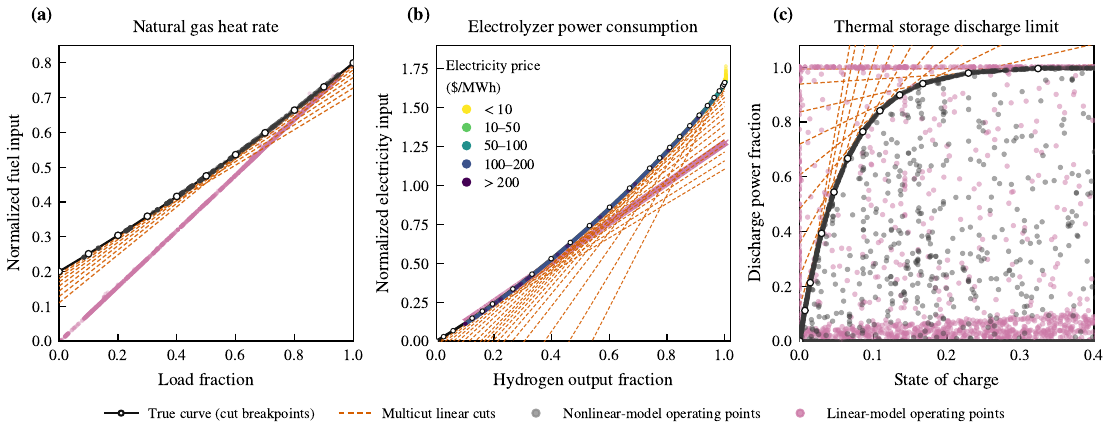}
\caption{Multicut approximation and operating points. (a) Natural gas heat rate, (b) electrolyzer power consumption and (c) TES discharge limit: true curve (breakpoints), multicut linear cuts, and operating points of the nonlinear model and of the linear model.}\label{fig:multicut}
\end{figure}

We express the curves in per unit terms and scale the constraints by the asset capacity. The bounds remain linear so the CEM can optimize capacity and operations jointly. We used small experiments and guidance from the literature to choose the number of segments for each technology \cite{heo_effects_2024}. We apply the multicut approximation to the heat rate of natural gas ($N=10$), the specific electricity consumption of the electrolyzer ($N=24$, from 25 measured points) and the discharge power capability of TES ($N=12$). Figure~\ref{fig:multicut} shows the cuts for each of the technologies and Fig.~\ref{fig:curves} the underlying technology curves.
The Li-ion degradation and charge stress, and hydro head dependence formulations are linearized through other means, as detailed in Appendices~\ref{app:li}-\ref{app:hydro}.
 
\subsection{Experimental design and metrics}

We evaluated the impact of including nonlinear characteristics by repeatedly optimizing the investment and dispatch decisions of our ERCOT case study with different combinations of nonlinearities, as described in Table~\ref{tab:design}. We set up our CEM so that each nonlinear formulation could be switched on or off, so that differences can be attributed to it. The experiments were organized in three stages: each nonlinearity alone, the fully linear against the fully nonlinear system, and targeted combinations that show how the response to one nonlinearity depends on the others. We ran a further experiment on the fully linear system, where we fixed the investment decisions to be within $\pm0.1\%$ of those from the linear model and then re-optimized its dispatch with the nonlinear formulations.

We performed each set of experiments under the 100\%, 75\% and 50\% emission caps described above. We found that NG-CCS generation significantly reduces the need for variable renewables and storage, so we ran our cases with and without it. Additionally, some technologies were not deployed at meaningful capacity under the looser emission limits. Therefore, we will focus on the results where each technology matters: natural gas under all caps, the electrolyzer under all caps with and without NG-CCS, and TES and Li-ion under all caps without NG-CCS and at the 50\% cap with NG-CCS. 

We report total system cost, installed capacity, dispatch, natural gas startups and capacity factors, hydrogen production and price duration curves. Storage dispatch differences between formulations are quantified with two metrics, both computed over the full year from the hourly net power of a technology in the linear and nonlinear formulations. The normalized root-mean-square error (NRMSE) is the root-mean-square difference between the two dispatch profiles, divided by the mean absolute dispatch of the linear formulation. It captures differences in both shape and magnitude, and a value of one means the typical deviation is as large as the typical linear dispatch. The Pearson correlation compares the two profiles regardless of scale, so it reflects only whether the technology is dispatched at the same times: values close to one mean similar timing, lower values mean the timing differs (formulas in Appendix~\ref{app:metrics}). Computational cost is measured as wall-clock time and as LP size (rows, columns and nonzeros). All runs used the Gurobi \cite{gurobi} barrier method with 32 threads.

\begin{table}[pos=H]\centering
\caption{Experimental design. NG: natural gas; EL: electrolyzer.}\label{tab:design}
\small
\renewcommand{\arraystretch}{1.35}
\begin{tabular}{@{}>{\raggedright\arraybackslash}p{2.8cm}>{\raggedright\arraybackslash}p{5.2cm}>{\raggedright\arraybackslash}p{7.2cm}@{}}
\toprule
Stage & Nonlinear technologies & System configurations \\
\midrule
Individual & One of NG, EL, TES, Li-ion, hydro & Caps 100/75/50\%, with and without NG-CCS, depending on the technology \\
Fully nonlinear & All five & Caps 100/75/50\%, with and without NG-CCS; fixed-capacity test at 50\% without NG-CCS \\
Combinations & Targeted subsets of two to four & 50\% without NG-CCS; 100\% without; 50\% with NG-CCS \\
\bottomrule
\end{tabular}
\end{table}
 
\section{Results}\label{sec:results}
 
\subsection{Accuracy of the multicut approximation}
 
The multicut approximation ensured that assets followed the nonlinear technology curves in almost all hours across the experiments, except when there were non-positive prices, as expected from Section~\ref{sec:multicut}. Figure~\ref{fig:multicut} compares the operating points of the linear and nonlinear formulations of three assets against their technology curves. Figure~\ref{fig:multicut}a shows that the fuel consumption of the natural gas assets matched the load-dependent heat rate curve closely. Similarly, the electrolyzer electricity consumption closely matched the nonlinear electricity-hydrogen curve, as shown in Figure~\ref{fig:multicut}b. As expected, the electrolyzer favors high-efficiency, low-throughput operation in periods when electricity prices are high, and the opposite when they are low. In hours with very low electricity prices, below 10~\$/MWh, the electrolyzer sometimes draws more electricity than the true curve requires for a given hydrogen output. This deviation acts like additional curtailment of surplus electricity at near-zero prices. Figure~\ref{fig:multicut}c shows that the TES discharge operating points lie on or below the discharge limit, as expected.

To quantify the accuracy of the approximation, Table~\ref{tab:multicut_accuracy} gives the deviation of the secant envelope from the technology curves and of the operating points of the nonlinear model from the envelope, relative to the value of the curve at the same output. The envelope stayed close to the technology curve for all three technologies, and the operating points lay on it, with the largest deviations for the electrolyzer in the very low-price hours described above.

\begin{table}[pos=H]\centering
\caption{Accuracy of the multicut approximation in the nonlinear model at the 50\% cap without NG-CCS.}\label{tab:multicut_accuracy}
\small
\renewcommand{\arraystretch}{1.2}
\begin{tabular*}{\linewidth}{@{\extracolsep{\fill}}lrrrrr@{}}
\toprule
 & & \multicolumn{2}{c}{Cuts vs.\ curve (\%)} & \multicolumn{2}{c}{Points vs.\ cuts (\%)} \\
\cmidrule(lr){3-4}\cmidrule(lr){5-6}
Curve & $N$ & Mean & Max & Mean & Max \\
\midrule
Natural gas heat rate & 10 & 0.04 & 0.11 & $<0.001$ & 0.014 \\
Electrolyzer power & 24 & 0.08 & 0.53 & 0.02 & 6.1 \\
TES discharge limit$^{a}$ & 12 & 0.14 & 0.54 & \multicolumn{2}{c}{points below the limit} \\
\bottomrule
\end{tabular*}
\par\smallskip\footnotesize $^{a}$ Percent of rated power. Relative to the limit itself, the deviation is 0.19\% on average and 4.4\% at most, larger because the limit approaches zero at low state of charge.
\end{table}

\subsection{Technology operation}\label{sec:operation}
The introduction of the nonlinearities changes how technologies are operated. They make it less economic for natural gas assets to operate at low loads, leading them to operate less flexibly. Storage, particularly Li-ion batteries, meets more of the varying portion of demand instead. However, the state-dependent limits on their charging and discharging power mean they are less readily available when needed. This particularly affects TES. In most cases, the result is that more Li-ion batteries are installed to ensure there is available capacity when needed.

\begin{figure}[pos=H]\centering
\includegraphics[width=\linewidth]{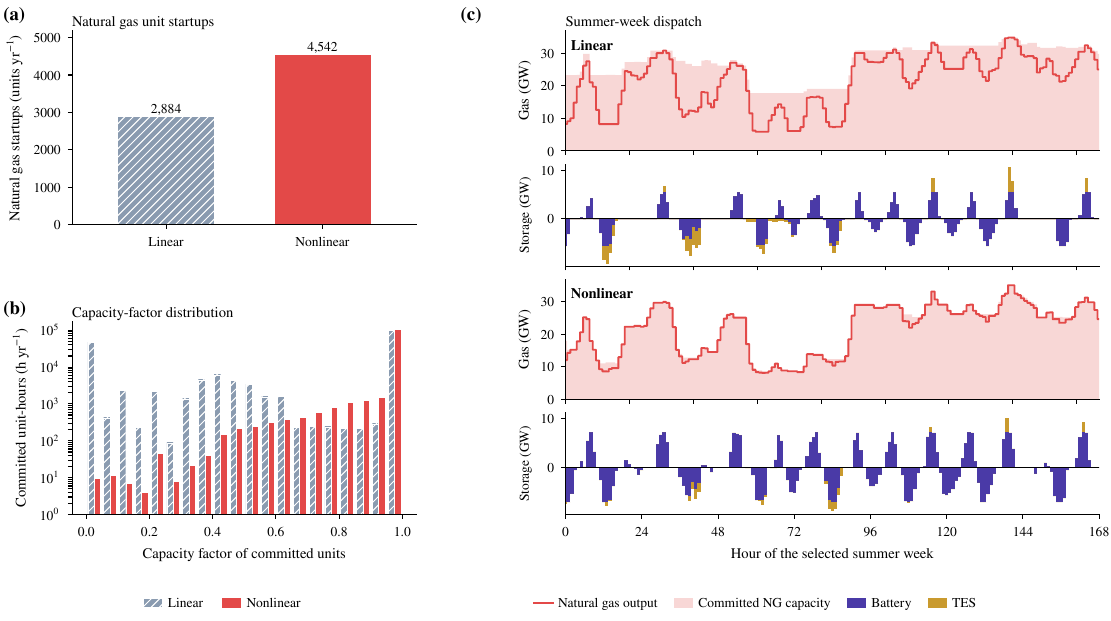}
\caption{Natural gas operation at the 50\% cap without NG-CCS, linear (hatched) and fully nonlinear (solid) formulations. (a) Annual unit startups. (b) Distribution of the capacity factor of committed units. (c) Dispatch over a summer week.}\label{fig:ngop}
\end{figure}

For natural gas assets, the part-load penalty changes the way units are committed. In the linear model, running a committed unit far below its nameplate capacity incurs no part-load penalty, so units remain online and follow demand by varying their output. With the output-dependent heat rate, this is penalized. The model therefore keeps fewer units online on average, operating at higher output (Fig.~\ref{fig:ngop}b), and switches units on and off more often, leading to more startups (Fig.~\ref{fig:ngop}a). This creates a trade-off between startup costs and higher heat rate costs. However, not all the flexibility of the linear formulation is recovered through startups and shutdowns: the natural gas dispatch is also flatter (Fig.~\ref{fig:ngop}c), as output stays close to the committed capacity and no longer follows the fast variations of the demand. These variations are instead met by storage. We quantify these variations by the root-mean-square deviation of the hourly output from its centered moving average, which is 10-20\% lower in the nonlinear formulation (Appendix~\ref{app:metrics}). Because we allowed for continuous unit commitment (Section~\ref{sec:methods}), our results probably overestimate the flexibility that can be met through startups and shutdowns, as units can be partially committed and follow demand in finer steps. In a smaller test case, requiring integer commitment changed the natural gas operation little (Fig.~\ref{fig:uc}).
The system-wide dispatch of the same week is shown in Fig.~\ref{fig:sysdisp}, and the corresponding natural gas operation with NG-CCS in Fig.~\ref{fig:ccs_ng_operation}.

\begin{figure}[pos=H]\centering
\includegraphics[width=\linewidth]{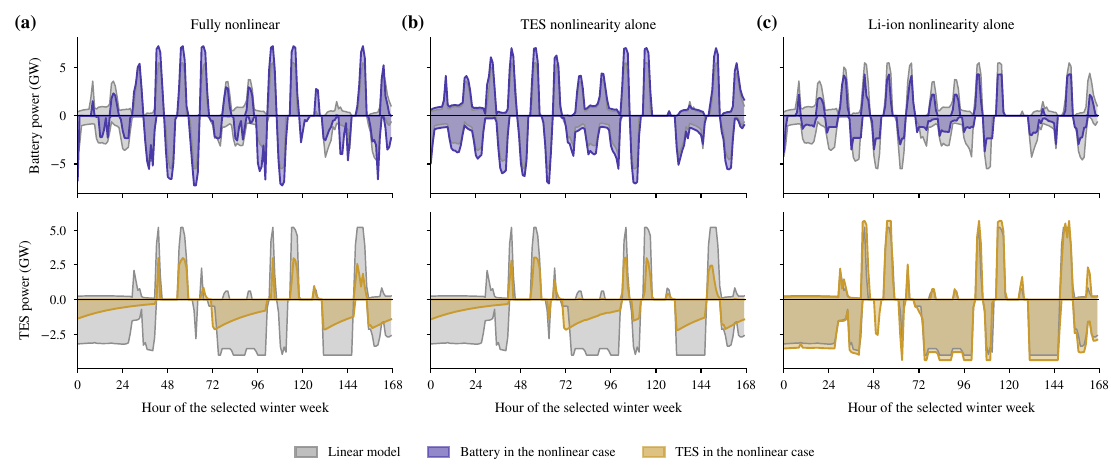}
\caption{Battery (top) and TES (bottom) power over a representative winter week at the 50\% cap without NG-CCS. Grey: linear model. Color: nonlinear case, (a) fully nonlinear, (b) TES nonlinearity alone, (c) Li-ion nonlinearity alone. Positive values are discharge and negative values are charge.}\label{fig:storagedisp}
\end{figure}

The storage nonlinearities change how it is operated within each cycle and how much is installed. Figure~\ref{fig:storagedisp} compares battery and TES dispatch of the linear model with three nonlinear cases over a representative winter week at the 50\% cap without NG-CCS: all nonlinearities together, the TES nonlinearity alone and the Li-ion nonlinearity alone. When the TES nonlinearity is introduced, the TES power is no longer constant within a cycle: the charging power decreases as the store is charged, and the discharge power decreases as it is discharged, as shown in Figs.~\ref{fig:storagedisp}a and b. This follows from the nonlinearity we added, since the power depends on the temperature difference between the bed and the fluid, which shrinks as the store fills or empties. This means TES charges and discharges more slowly for a given nameplate capacity. The low TES conversion efficiency from heat to electricity (35\%) makes the effect stronger. Delivering a given amount of electricity requires charging about three times as much energy, which must be stored in the hours of low prices, so slow charging is a greater impediment. This reduces the competitiveness of TES versus batteries, leading to an approximately 40\% reduction in TES capacity and a commensurate increase in battery capacity, under the 50\% emission cap. The change is greater under the looser, 100\% cap, as detailed in Table~\ref{tab:storagedisp}.

The battery shows the effect of charge stress when the Li-ion nonlinearity is introduced. Figure~\ref{fig:storagedisp}c shows that the Li-ion batteries frequently reach high charging power and then have to reduce their charging rate because fast charging builds up charge stress. In this case, the TES substitutes for the Li-ion battery, reducing the battery capacity. Charge stress is less of an issue when both storage nonlinearities are present (Figure~\ref{fig:storagedisp}a) because the Li-ion substitute for TES, so the greater Li-ion capacity means the charge rate is lower relative to the energy capacity. In these joint cases, the battery makes up the discharge peaks that the TES can no longer deliver, as shown in Fig.~\ref{fig:storagedisp}a. Figure~\ref{fig:ccs_battery_tes} shows the same analysis of the battery and TES dispatch for the 50\% cap with NG-CCS.

Table~\ref{tab:storagedisp} compares the storage dispatch profiles over the full year. It shows that the dispatch profile of each asset is not just scaled by the installed capacity but has differences in pattern too. NRMSE is normalized by the dispatch of the linear formulation and captures differences in both the shape and the magnitude of the profile, while the Pearson correlation $r$ is insensitive to scale and reflects only changes in shape and timing. 
With all nonlinearities, the Li-ion NRMSE is 1.065 under the 50\% emission cap, which could be due to the 43.4\% increase in capacity. However, the fact that its $r$ is less than 1.0 indicates a deviation in dispatch pattern. The same holds true for the other technologies. The deviation is largest for the technologies with nonlinearities: with the TES nonlinearity alone TES dispatch deviates strongly while battery dispatch remains close to the linear one, and with the Li-ion nonlinearity alone the battery deviates more than TES. With all nonlinearities the deviation grows with the emissions cap, most strongly for the battery. Part of this is because the linear system uses less storage at looser caps, so the same change in dispatch is large relative to the linear profile, but the lower correlation shows that the shape of the profile also changes.

One additional benefit of our nonlinear state-of-charge constraint is that it reduces spurious simultaneous charging and discharging in linear storage formulations. All three TES subplots in Fig.~\ref{fig:storagedisp} show that the linear TES model sometimes charges and discharges simultaneously. This does not impact the economics of the system when electricity is cheap, which is likely when charging. Introducing the state-of-charge dependency on charging and discharging power means that the system can rarely support both at a high rate. Over the full year at the 50\% cap, the linear TES charges and discharges simultaneously in 1{,}756 hours, against 62 hours for the nonlinear TES. 

The electrolyzer responds to the load dependence of its efficiency. Its efficiency is highest at part load. When electricity has a positive price it operates mostly at part load and high efficiency. When prices are near zero and surplus electricity is available, the lower efficiency at high load costs little, and the electrolyzer runs at high load in those short periods.

\begin{table}[pos=H]\centering
\caption{Annual dispatch deviation of storage from the linear formulation and change in installed capacity (TES power, battery energy), without NG-CCS.}\label{tab:storagedisp}
\small
\begin{tabular*}{\linewidth}{@{\extracolsep{\fill}}llrrr@{}}
\toprule
Case & Technology & NRMSE & $r$ & Capacity change \\
\midrule
All nonlinearities, 50\% cap & TES & 1.047 & 0.817 & $-42.4\%$ \\
 & Battery & 1.065 & 0.891 & $+43.4\%$ \\
All nonlinearities, 100\% cap & TES & 1.543 & 0.810 & $-63.2\%$ \\
 & Battery & 5.584 & 0.776 & $+278.7\%$ \\
\midrule
TES alone, 50\% cap & TES & 0.992 & 0.849 & $-41.5\%$ \\
 & Battery & 0.471 & 0.982 & $+36.9\%$ \\
Li-ion alone, 50\% cap & TES & 0.394 & 0.971 & $+9.0\%$ \\
 & Battery & 0.606 & 0.942 & $-20.7\%$ \\
\bottomrule
\end{tabular*}
\end{table}

\subsection{System cost and installed capacity}
\label{sec:results_cost_investment}
\begin{figure}[pos=H]\centering
\includegraphics[width=\linewidth]{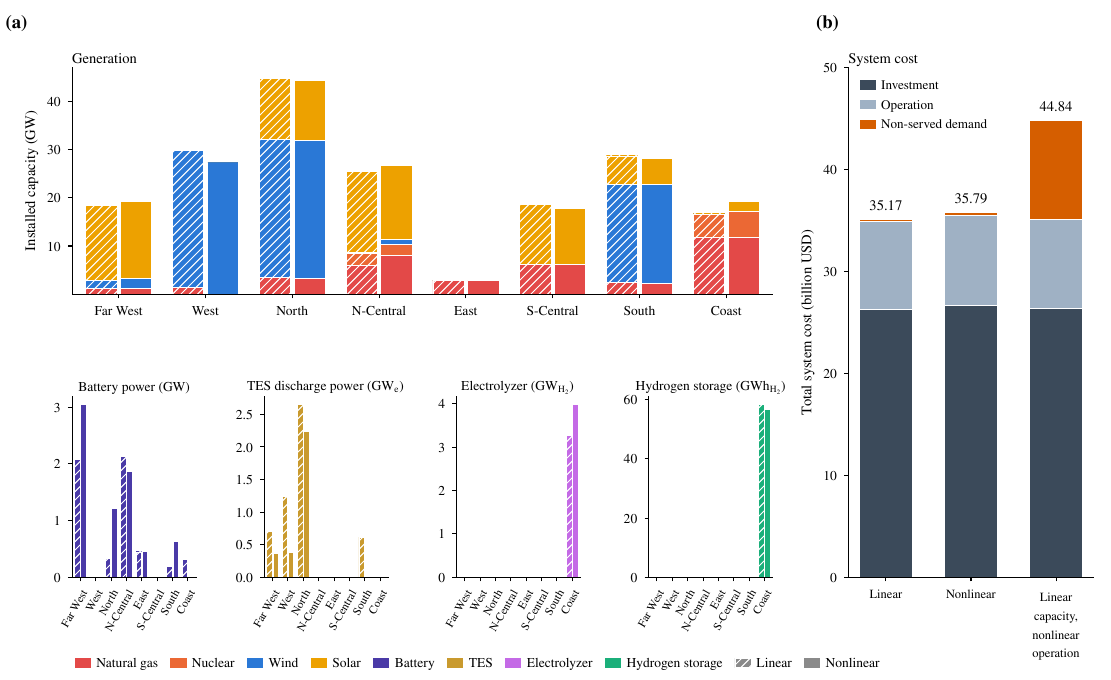}
\caption{Installed capacity and system cost at the 50\% cap without NG-CCS. (a) Installed capacity per weather zone for the linear (hatched, left bar of each pair) and fully nonlinear (solid, right bar) formulations: generation (top) and battery power, TES discharge power, electrolyzer and hydrogen storage (bottom). (b) Total system cost (billion USD) split into investment, operation and non-served demand for the linear formulation, the nonlinear formulation, and the linear capacity plan operated with the nonlinear model (fixed capacities).}\label{fig:capacity}
\end{figure}

The changes in operation propagate to the installed capacity, mainly in the flexibility technologies. At the 50\% cap without NG-CCS, the nonlinear formulation shifts installed flexibility from TES towards batteries: TES power capacity decreases by 42.4\% and battery energy capacity increases by 43.4\%. The electrolyzer capacity increases by 21.7\% (Table~\ref{tab:capacity}). The other technologies change little: natural gas capacity changes by 0.6\% and the changes in nuclear, solar and wind are small. Zone by zone (Fig.~\ref{fig:capacity}a), the generation fleet is almost unchanged, whereas the flexibility technologies move: TES discharge power falls in Far West, West and North and disappears in South, while battery power rises in Far West, North and South. The electrolyzer and hydrogen storage are located in the Coast zone in both formulations, and the electrolyzer is larger in the nonlinear case.

The same shift occurs at the other caps and is larger when the cap is looser (Table~\ref{tab:capacity}). Battery energy capacity increases by 278.7\% at the 100\% cap, TES power capacity decreases by 63.2\%, and electrolyzer capacity increases by 29.8\%. Natural gas capacity changes by less than 3\% at all caps.

Total system cost changes much less than the capacity mix: it increases by 1.75\%, 2.89\% and 2.42\% at the 50\%, 75\% and 100\% caps. At the 50\% cap, total cost is \$$35.17$ billion for the linear and \$$35.79$ billion for the nonlinear formulation (Fig.~\ref{fig:capacity}b), with higher investment and higher operating cost in the nonlinear case. The installed capacity and system cost for the 50\% cap with NG-CCS are shown in Fig.~\ref{fig:ccs_capacity_cost}.
 
\begin{table}[pos=H]\centering
\caption{Change in installed capacity and total cost, fully nonlinear vs linear, without NG-CCS.}\label{tab:capacity}
\small
\begin{tabular*}{\linewidth}{@{\extracolsep{\fill}}lrrr@{}}
\toprule
 & 50\% cap & 75\% cap & 100\% cap \\
\midrule
Natural gas & $+0.6\%$ & $-0.2\%$ & $+2.5\%$ \\
Nuclear & $+5.2\%$ & -- & -- \\
Solar & $-0.2\%$ & $+3.2\%$ & $+1.5\%$ \\
Wind & $+0.3\%$ & $+3.2\%$ & $+4.1\%$ \\
Battery power & $+31.5\%$ & $+82.5\%$ & $+245.4\%$ \\
Battery energy & $+43.4\%$ & $+83.3\%$ & $+278.7\%$ \\
TES power & $-42.4\%$ & $-48.7\%$ & $-63.2\%$ \\
Electrolyzer & $+21.7\%$ & $+29.8\%$ & $+29.8\%$ \\
H$_2$ storage & $-2.7\%$ & $+30.8\%$ & $+1.5\%$ \\
\midrule
Total cost & $+1.75\%$ & $+2.89\%$ & $+2.42\%$ \\

\bottomrule
\end{tabular*}
\end{table}

\subsection{Operating a linear capacity plan nonlinearly}
We now assess the investment plan of the linear model by re-dispatching it under the more detailed operating constraints. The optimized cost results in Section~\ref{sec:results_cost_investment} are within a few percent of each other, but each formulation is allowed to dispatch the system under its own operating assumptions. For this test, we constrain capacities to within $\pm0.1\%$ of the linear solution and re-optimize operation with the nonlinear formulation. At the 50\% cap without NG-CCS, this raises the total cost of the linear model from \$35.2 billion by 27.5\% to \$44.8 billion, compared to \$35.8 billion for the nonlinear model (Fig.~\ref{fig:capacity}b). Investment is the same in the linear and fixed-capacity cases by construction, so the increase is operational. About 98\% of the increase is non-served electricity demand, which is penalized at 5{,}000~\$/MWh. A large portion of this non-served demand is due to the electrolyzer. The nonlinear electrolyzer is less efficient than the linear formulation at high throughput, so the electrolyzer requires more electricity in the fixed-capacity test to meet the fixed hydrogen demand. When the linear electrolyzer formulation is used and the other technologies are nonlinear, the total cost increase in the fixed-capacity test is only 8.0\%, so the electrolyzer accounts for roughly 71\% of the total cost increase. The electrolyzer is 21-30\% larger when investments are chosen under the nonlinear constraints, and the additional capital cost is outweighed by the lower electricity use, since a larger electrolyzer can operate at part load, where it is more efficient. These results show that a capacity mix that appears adequate under linear operation can leave demand unserved when technologies operate nonlinearly.
 
\subsection{Interactions between nonlinearities}
 
Table~\ref{tab:individual} summarizes each nonlinearity separately. The natural gas heat rate has the broadest effect, since it changes the dispatch of the thermal fleet and, under tight caps, renewable and storage investment. TES and Li-ion mainly redistribute flexibility within the storage portfolio (Table~\ref{tab:storagedisp}), the electrolyzer nonlinearity changes the sizing and operation of the electrolyzer, and the hydro head dependence has no system-level effect in the cases studied. 
 
\begin{table}[pos=H]\centering
\caption{Main effects of each nonlinear formulation applied alone.}\label{tab:individual}
\small
\renewcommand{\arraystretch}{1.35}
\begin{tabular}{@{}>{\raggedright\arraybackslash}p{2.9cm}>{\raggedright\arraybackslash}p{5.0cm}>{\raggedright\arraybackslash}p{5.0cm}>{\raggedright\arraybackslash}p{2.2cm}@{}}
\toprule
Nonlinearity & Investment effect & Operational effect & Cost change \\
\midrule
NG heat rate & At the 50\% cap renewable and storage capacity increase & Higher loading of committed units, substantially more startups & $+0.7$ to $+1.0\%$ \\
Electrolyzer & Electrolyzer capacity $+5.7$ to $+33.5\%$ & More part-load operation at positive prices, short high-load periods at near-zero prices & $+0.8$ to $+1.2\%$ \\
TES state of charge & TES about $-42\%$; battery $+28$ to $+37\%$ & Lower TES use, more battery use & $+0.25\%$ \\
Li-ion degradation, charge stress & Battery power $-21.8\%$, energy $-20.7\%$ & Battery throughput about $-40\%$; more TES flexibility & $+0.21\%$ \\
Hydro head & Negligible & Small plant-level changes & $<0.01\%$ \\
\bottomrule
\end{tabular}
\end{table}
 
\begin{figure}[pos=H]\centering
\includegraphics[width=\linewidth]{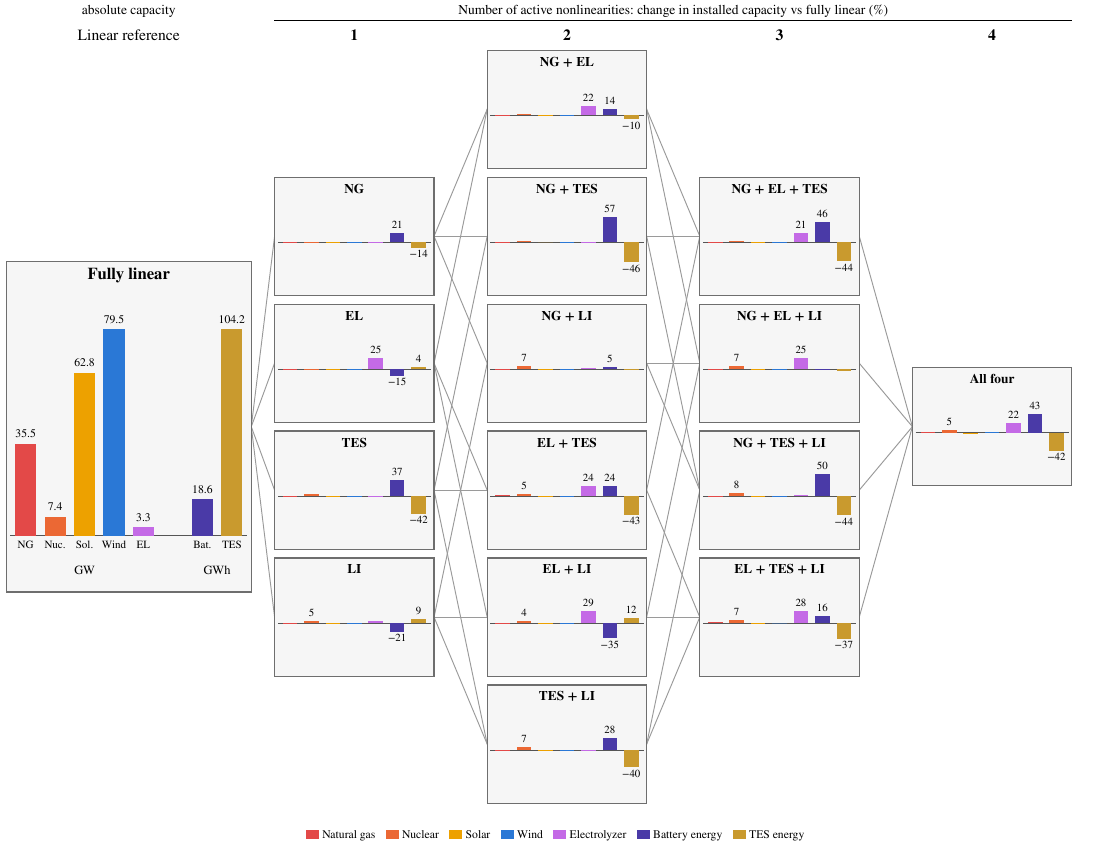}
\caption{Change in installed capacity as nonlinearities are progressively combined, at the 50\% cap without NG-CCS.}\label{fig:interaction}
\end{figure}

Adding multiple nonlinearities leads to effects which differ from the sum of the effects of the individual nonlinearities. Interactions are assessed by tracing the capacity of a technology across combinations (Fig.~\ref{fig:interaction}), at the 50\% cap without NG-CCS. The battery shows the strongest dependence. Adding just the Li-ion nonlinearity decreases battery energy capacity by 20.7\%; the TES nonlinearity alone increases it by 36.9\%; both together give $+27.5\%$. Further adding the natural gas nonlinearity leads to a $+50.3\%$ change in battery capacity, which then falls to $+43.4\%$ in the fully nonlinear case. The physical battery model is the same in all combinations, but its investment value changes because the flexibility provided by other technologies changes. The electrolyzer and TES responses are more stable: electrolyzer capacity changes by $+21.6\%$ to $+28.6\%$ across combinations ($+25.2\%$ alone), and TES capacity by $-39.6\%$ to $-46.4\%$ ($-41.5\%$ alone). The same trend holds at the 100\% cap without NG-CCS and at the 50\% cap with NG-CCS, though with different magnitudes. The dependence of a response on other nonlinearities is therefore itself technology- and system-dependent.
 
\subsection{Computational cost}
 
\begin{figure}[pos=H]\centering
\includegraphics[width=\linewidth]{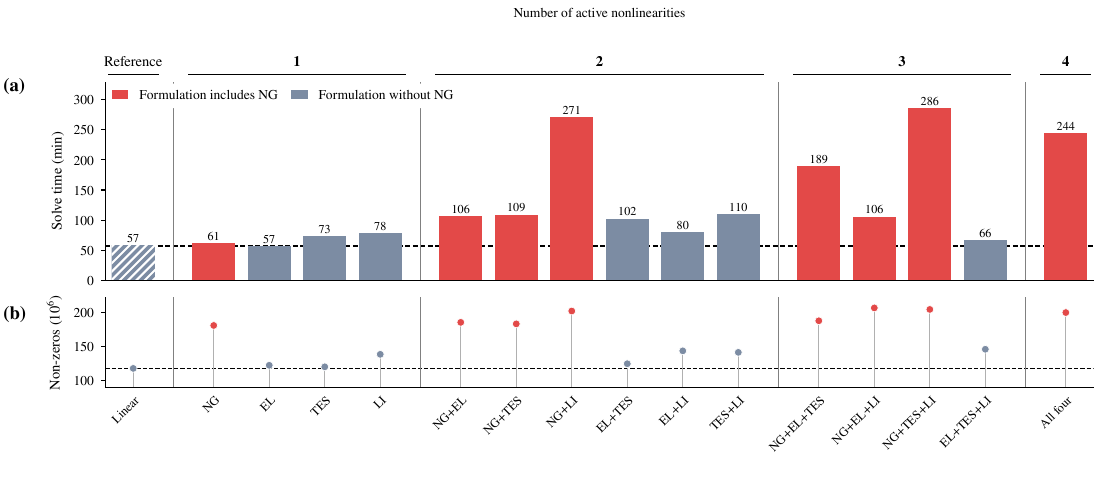}
\caption{Computational cost of all 15 nonlinear combinations and the linear reference (dashed line), at the 50\% cap without NG-CCS. (a) Wall-clock solve time in minutes. (b) Number of non-zeros of the model after presolve ($10^6$). NG: natural gas; EL: electrolyzer; TES: thermal energy storage; LI: Li-ion.}\label{fig:time}
\end{figure}

Adding the detailed operational constraints increased the solve time but the computational cost is formulation specific and did not grow monotonically with the number of details added (Fig.~\ref{fig:time}). At the 50\% cap without NG-CCS the fully linear reference takes 57 minutes. Adding the single nonlinearities takes 61 (natural gas), 57 (electrolyzer), 73 (TES) and 78 minutes (Li-ion). Adding further nonlinearities is more variable: the electrolyzer-TES-Li-ion formulation takes 66 minutes, whereas natural gas with Li-ion takes 271 minutes and natural gas with TES and Li-ion 286 minutes, and the fully nonlinear model takes 244 minutes. The formulations with nonlinear natural gas are larger models, with 180-205 million non-zeros against 120-145 million for those without it (Fig.~\ref{fig:time}b). However, model size alone does not explain the solve time: the natural gas case is the largest single-nonlinearity model but takes only four minutes longer than the linear reference, whereas the Li-ion case adds more than 20 minutes despite having fewer non-zeros. The slow cases generally involve natural gas and Li-ion. Solve times for the other system configurations are given in Fig.~\ref{fig:timesup}. The times were measured on a shared node and are subject to run-to-run variation; they indicate observed requirements under this solver and hardware, not algorithmic complexity.
 
\section{Discussion}\label{sec:discussion}
The results show that the more detailed operating constraints are needed for higher-fidelity CEMs. These constraints change the commitment of natural gas assets, the dispatch profiles of storage technologies, and they also shift the capacity mix away from TES and towards batteries. These findings demonstrate that technology comparisons in CEMs are not simply comparisons of capital and variable costs. In fact, changes in operational characteristics can lead to different investment decisions and change the competition between technologies that provide similar services to the system. This is consistent with previous studies examining individual nonlinear technology characteristics in capacity expansion models \cite{heo_effects_2024, ek_falth_trade-offs_2023, schofield_dynamic_2024, heo_decomposition_2025}.

Energy system modelers can decide the appropriate level of operational detail to include depending on the objectives of their modeling study and the technologies being investigated. We identify several considerations depending on the focus of the study:
\begin{itemize}
\setlength\itemsep{2pt}
\item \textbf{Aggregate system costs:} If the primary objective is to estimate total system cost, a linear formulation may provide a sufficiently close approximation. However, the resulting capacity plan should ideally be re-dispatched under more detailed operating constraints to check whether it can still meet demand. As our results demonstrate, similar optimized costs do not necessarily imply that the resulting capacity plans are equally adequate under more realistic operating conditions.

\item \textbf{Generation technologies:} For studies investigating generation investment or dispatch, nonlinear characteristics are particularly relevant for technologies expected to make a substantial contribution to the system. For example, the natural gas heat-rate nonlinearity had broad effects on dispatch and investment, whereas the hydro head dependence had negligible system-level effects in our case study as it was a small part of the capacity mix. The importance of representing these nonlinearities depends on the expected deployment and utilization of the technology. The operating limitations of technologies which are substantially deployed can affect not only their own utilization but also the investment requirements of other technologies. 

\item \textbf{Flexibility technologies:} For studies investigating storage and other flexibility options, the operational characteristics of competing technologies should be considered jointly. Their relative value depends on the limitations of the alternatives available to provide the same service. Assessing each technology nonlinearity independently may give a misleading picture of their competitiveness. Simplifying the operation of one flexibility technology can affect the relative value of another, even when its model remains unchanged. In our case, the response of the battery changed when the other nonlinearities were represented because multiple technologies compete to provide flexibility to the system. As a result, technologies that play a similar role in the system should be given the same level of detail. Otherwise, the model will optimize the system favoring the assets that are advantaged by simplified operation and lower fidelity.

\item \textbf{Demand-side technologies:} Nonlinearities in demand-side technologies can affect the timing and quantity of electricity consumption, and also prices and non-served demand. The electrolyzer is larger in the nonlinear model, which lets it run at part load most of the time, where it is more efficient, and at high output when cheap surplus electricity is available. The higher consumption of surplus electricity reduces the number of hours with near-zero prices. When the linear capacity plan is operated nonlinearly, the electrolyzer is also the main contributor to the increase in non-served demand.
\end{itemize}

The need for operational detail is also greater when a technology involves competing operational trade-offs. The electrolyzer is an example: it is not clear in advance whether the higher-fidelity model makes it better or worse. Capturing these trade-offs can be important for correctly valuing a technology and its contribution to the system.

The additional operational detail should not be included by default. Although the multicut approximation allows these nonlinear characteristics to be represented while retaining a linear programming formulation, the computational cost varies considerably between formulations. Some individual nonlinearities add little solve time, while certain combinations with natural gas are several times slower. No general rule holds, so the appropriate level of detail must be judged in the context of the system, technology mix and objectives of each study. Sensitivity studies and small trial runs, in which individual nonlinearities are added to a linear reference model, can help identify which technologies need operational detail before it is added to the full model. Re-dispatching linear investment plans under more detailed operating constraints provides a practical way to identify the consequences of simplifying operational assumptions.

The quantitative effects observed here are specific to our greenfield ERCOT case study and should not be directly extrapolated to other systems. Rather, our results demonstrate why operational detail can matter and provide a formulation that allows its effects to be investigated while retaining a linear optimization problem.

\section{Conclusions}\label{sec:conclusions}
We introduced five technology nonlinearities in a greenfield ERCOT capacity expansion model and compared them with a fully linear reference. The detail changes total cost by at most 2.9\% but shifts installed flexibility from thermal storage to batteries and changes operation of natural gas and storage. A capacity plan made with linear operation costs 27.5\% more when operated nonlinearly, through non-served demand. The effect of a nonlinearity depends on which other technologies are represented, so technologies that compete to provide the same service should be modeled with the same level of detail. A binary-free multicut formulation keeps the model a linear program, with computational cost that depends on the combination of nonlinearities. Operational detail is therefore most useful for technologies with a relevant share of the system, and a linear capacity plan should be re-dispatched under the detailed constraints to check its adequacy. The quantitative results are specific to our case study. Future work includes calibration to measured data, other power systems and simplified linear approximations of the most consequential effects.

\appendix
\numberwithin{equation}{section}
\numberwithin{figure}{section}
\numberwithin{table}{section}
\input{appendix}

\printcredits

\section*{Declaration of competing interests}
The authors declare that they have no known competing financial interests or personal relationships that could have appeared to influence the work reported in this paper.

\section*{Data and code availability}
The code, case-study inputs and results 
are publicly available at: \url{https://doi.org/10.5281/zenodo.23881163}.

\section*{Acknowledgements}
The authors acknowledge the developers of MacroEnergy.jl \cite{macdonald_macroenergyjl_2025, macroenergy_v2-0} for the development of the open-source framework used in this study.

\section*{Funding}
This work was supported by the Zeno Karl Schindler Foundation (master thesis grant). 

\section*{Declaration of generative AI use}
During the preparation of this work the authors used Claude (Anthropic) for the purpose of improving the overall writing style. After using this tool, the authors reviewed and edited the content as needed and take full responsibility for the content of the published article.

\bibliographystyle{model1-num-names}
\bibliography{References}

\end{document}

%% file: appendix.tex
\section{ERCOT case study}\label{app:ercot}

The model represents electricity, natural gas, CO$_2$, uranium, water and biomass as commodities, with CO$_2$ emissions constrained by a system-wide cap. Intrazonal lines are omitted. Investment and O\&M costs, ramp rates and minimum up and down times are specified by technology category, with capacity, cost and performance data from PyPSA-USA 2030. The cost and efficiency parameters are listed in Table~\ref{tab:tech_parameters}. All runs used the Gurobi barrier method with 32 threads on a shared node.

\begin{table}[pos=H]
\centering
\caption{Cost and efficiency parameters of the technologies in the ERCOT 2030 case. Investment costs are annualized at a 10\% discount rate over the technology lifetime. Gas efficiencies are the full-load range across the plant fleet (inverse of the heat rate). The TES costs include the 40\% reduction described in Section~\ref{sec:methods}.}
\vspace{6pt}
\label{tab:tech_parameters}
\footnotesize
\setlength{\tabcolsep}{4pt}
\begin{tabular*}{\linewidth}{@{\extracolsep{\fill}}llrrrrr@{}}
\toprule
Technology & Basis & \makecell[r]{Investment\\(k\$/unit)} & \makecell[r]{Fixed O\&M\\(k\$/unit-yr)} & \makecell[r]{Variable O\&M\\(\$/MWh)} & \makecell[r]{Lifetime\\(yr)} & \makecell[r]{Efficiency\\(\%)} \\
\midrule
\multicolumn{7}{@{}l}{\textit{Generation}} \\
Gas combined cycle & MW & 1{,}403.3 & 31.8 & 1.77 & 30 & 25.6--60.3 \\
Gas combustion turbine & MW & 1{,}270.5 & 25.0 & 0.48 & 30 & 22.7--35.6 \\
Gas steam turbine & MW & 1{,}270.5 & 25.0 & 0.89 & 30 & 21.8--46.1 \\
Gas reciprocating engine & MW & 1{,}270.5 & 25.0 & 0.00 & 30 & 20.9--24.8 \\
Gas with CCS (NG-CCS) & MW & 2{,}523.2 & 56.4 & 4.32 & 30 & 49.9 \\
Nuclear & MW & 7{,}616.4 & 175.0 & 5.63 & 60 & 30.2 \\
Solar PV & MW & 1{,}193.5 & 18.0 & 0 & 30 & -- \\
Onshore wind & MW & 1{,}408.0 & 29.3 & 0 & 30 & -- \\
Biomass, landfill gas & MW & 7{,}447.5 & 255.1 & 8.18 & 30 & -- \\
Biomass, wood & MW & 5{,}246.9 & 179.7 & 5.76 & 30 & -- \\
Hydro (existing) & MW & -- & 92.0 & 0 & -- & 100 \\
H$_2$ turbine & MW & 1{,}427.7 & 27.8 & 1.85 & 30 & 55.4 \\
\midrule
\multicolumn{7}{@{}l}{\textit{Storage and conversion}} \\
Battery (power) & MW & 433.0 & 20.2 & 0 & 20 & 92.0$^{a}$ \\
Battery (energy) & MWh & 254.5 & 6.4 & -- & 20 & -- \\
TES (charge, heater) & MW$_\mathrm{e}$ & 12.4 & 0.25 & 0 & 20 & 98.8 \\
TES (discharge, turbine) & MW$_\mathrm{th}$ & 330.2 & 6.6 & 0 & 20 & 35.0 \\
TES (energy) & MWh$_\mathrm{th}$ & 15.3 & 0.31 & -- & 20 & -- \\
Electrolyzer & MW$_\mathrm{e}$ & 1{,}376.7 & 30.0 & 0.30 & 30 & 78.1 \\
H$_2$ storage (energy) & MWh$_{\mathrm{H}_2}$ & 19.7 & 0.032 & -- & 20 & -- \\
H$_2$ storage (charge) & MW$_{\mathrm{H}_2}$ & 72.7 & -- & -- & 20 & -- \\
\midrule
\multicolumn{7}{@{}l}{\textit{Fuel prices (\$/MWh of fuel) and non-served demand (\$/MWh of electricity)}} \\
Natural gas & & 10.80 & & & & \\
Uranium & & 2.78 & & & & \\
Non-served demand & & 5{,}000 & & & & \\
\bottomrule
\end{tabular*}
\par\smallskip\footnotesize $^{a}$ Charge and discharge efficiency each.
\end{table}

\section{Technology curves}\label{app:curves}

\begin{figure}[pos=H]\centering
\includegraphics[width=\linewidth]{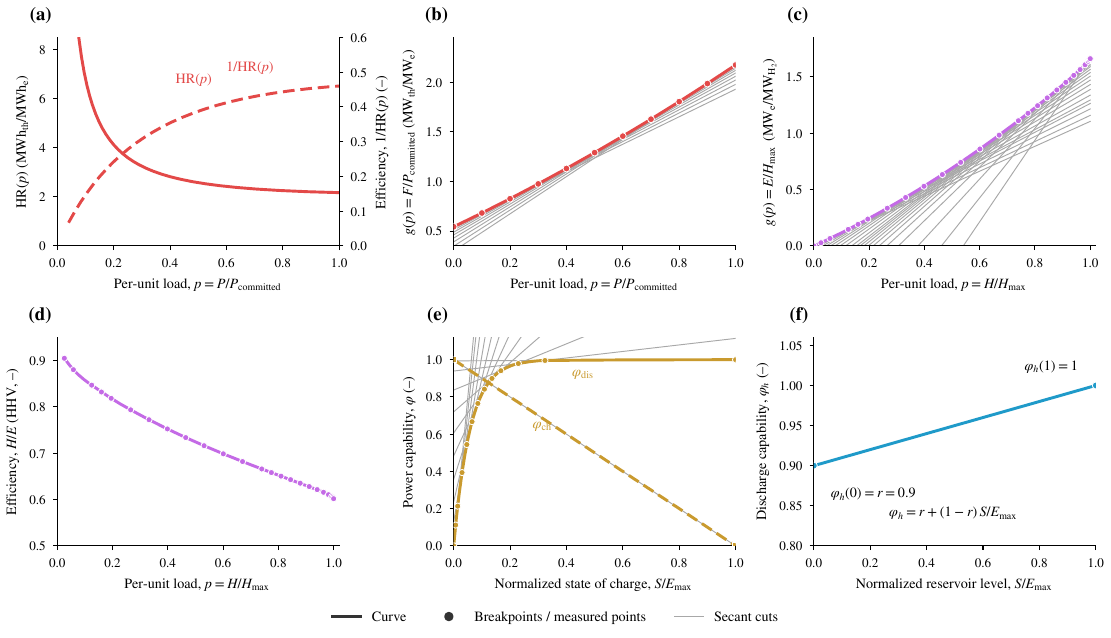}
\caption{Technology curves and their linear approximation. (a) Natural gas heat rate $\mathrm{HR}(p)$ and efficiency $1/\mathrm{HR}(p)$. (b) Per-unit fuel curve $g(p)=F/P_{committed}$ with its secant cuts. (c) Per-unit electricity curve of the electrolyzer, $g(p)=E/H_{\max}$, with measured points and cuts. (d) Electrolyzer efficiency (HHV basis). (e) TES discharge ($\varphi_{\mathrm{dis}}$) and charge ($\varphi_{\mathrm{ch}}$) power capability against the normalized state of charge, with cuts. (f) Head-dependent hydro discharge capability.}\label{fig:curves}
\end{figure}

\section{Natural gas}\label{app:ng}
The aim is to represent the nonlinear operating efficiency of a natural gas unit in the LP, with the installed capacity $P_{\max}$ as a decision variable. Each unit has a nameplate capacity $P^{\mathrm{unit}}$ and $u_t$ units are online in hour $t$ (relaxed to a continuous value). The committed capacity is $P_{\mathrm{committed},t}=u_t\,P^{\mathrm{unit}}$ and is bounded by the installed capacity, $P_{\mathrm{committed},t}\le P_{\max}$. The efficiency is $\varepsilon=P/F$, with $F$ the fuel consumption and $P$ the power output. It is lower at part load, because of off-design operation of the turbine and losses that do not scale with output, and highest at full load, consistent with the canonical part-load curves in the literature \cite{ali_motamed_part-load_2024, liu_simulation_2018}. The heat rate $\mathrm{HR}=F/P=1/\varepsilon$ is therefore highest at low load and decreases towards full load (Fig.~\ref{fig:curves}a). It is approximated by
\begin{equation}
\mathrm{HR}(p)=\frac{a}{p}+b+c\,p,\qquad a,b,c>0,\qquad p_t=\frac{P_t}{P_{\mathrm{committed},t}},
\end{equation}
whose minimum $p^\star=\sqrt{a/c}$ falls outside $[0,1]$ for the parameters used, so that $\mathrm{HR}$ decreases monotonically towards full load.

We define $g(p):=F/P_{\mathrm{committed}}$. With $P=p\,P_{\mathrm{committed}}$,
\begin{equation}
g(p)=\mathrm{HR}(p)\,p=\left(\frac{a}{p}+b+c\,p\right)p=a+b\,p+c\,p^2.
\end{equation}
This is a strictly convex quadratic with positive intercept $g(0)=a$, where $a$ is the no-load fuel rate, $b$ the dominant per-MWh fuel rate and $c$ the rising marginal heat rate at high load (Fig.~\ref{fig:curves}b). It depends only on $p$, is convex and can be approximated by $N$ secants.

Applying the multicut method (Section~\ref{sec:multicut}) to $g(p)$ gives, for each segment $n=1,\dots,N$, a secant lower bound on the fuel use. The original constraint $F_t\ge P_{\mathrm{committed},t}\,g(p_t)$ becomes
\begin{equation}
F_t\ge m_nP_t+c_n\,P_{\mathrm{committed},t},\qquad n=1,\dots,N,
\end{equation}
with $N=10$ secants. $P^{\mathrm{unit}}$ is a constant, so $P_{\mathrm{committed},t}=u_tP^{\mathrm{unit}}$ is linear in the decision variables, the constraint is linear in $P_t$ and $u_t$, and the LP sizes and dispatches the fleet jointly. This formulation is equivalent to the piecewise-linear fuel-use representation implemented in GenX, with segment intercepts scaled by the number of committed units \cite{Bonaldo_GenX_2026}.

The curve is not fitted to measured data for each unit or technology archetype. A single dimensionless canonical shape, $g(p)=a_0+b_0p+c_0p^2$ with $(a_0,b_0,c_0)=(0.2,0.5,0.1)$, is used identically for natural gas with and without carbon capture and is rescaled to the full-load heat rate $\mathrm{HR}_{\mathrm{ref}}$ of each archetype. The reference heat rate at $p=1$ therefore differs between archetypes, while the relative shape of the fuel and efficiency relationships remains unchanged.

\paragraph{Unit commitment and startups.} The 165 gas units have commitment constraints with the commitment variables relaxed to continuous values. Startup fuel and cost are charged on cold starts only. Let $n^{\mathrm{su}}_t$ and $n^{\mathrm{sd}}_t$ be the number of units started and shut down in hour $t$, $n^{\mathrm{hot}}_t\ge0$ the number of hot starts and $\tau$ the cooldown window in hours. Then
\begin{align}
n^{\mathrm{hot}}_t&\le n^{\mathrm{su}}_t,\\
n^{\mathrm{hot}}_t&\le \sum_{h=1}^{\tau}\bigl(n^{\mathrm{sd}}_{t-h}-n^{\mathrm{hot}}_{t-h}\bigr),
\end{align}
and the number of cold starts is $n^{\mathrm{cold}}_t=n^{\mathrm{su}}_t-n^{\mathrm{hot}}_t$. A hot start is possible only by reusing a unit that shut down within the previous $\tau$ hours and has not already been reused. For $\tau=0$ the sum is empty and the formulation reduces to the baseline, in which every startup is charged. This refinement is linear and is part of the baseline model. The aggregate bound does not record how long each unit has been down, so it enforces that hot starts are preferred over cold ones but not that the units closest to leaving the window are reused first.

\section{Electrolyzer}\label{app:el}
The formulation mirrors the natural gas case, with the same per-unit transformation and multicut linearization. Let $E$ be the electricity consumed, $H$ the hydrogen output and $H_{\max}$ the installed hydrogen production capacity, a decision variable. All hydrogen quantities are energy flows on a higher-heating-value (HHV) basis, so that $E$ and $H$ share the same units (MW). The efficiency is $\varepsilon=H/E$. Contrary to natural gas, it is highest at part load and decreases towards full load, because the higher current density raises the activation and ohmic overpotentials (Fig.~\ref{fig:curves}d). The specific electricity consumption $s=E/H=1/\varepsilon$, the analogue of the heat rate, is lowest at low load and increases monotonically towards full load.

No analytic form is assumed for $s(p)$. The curve is built from measured points, the hydrogen mass flow $\dot m_n$ (t/h) and the electricity draw $E_n$ (MW) at each tested load, $n=0,\dots,N$. Each mass flow is converted to an energy flow, $H_n=\dot m_n\,\mathrm{HHV}$, so both axes are in MW.

The normalized load is $p=H/H_{\max}$. The reference against which the measured curve is normalized must be the rated capacity of the tested device, $H_{\mathrm{ref}}=\max_nH_n=\dot m_{\max}\,\mathrm{HHV}$. The points in per-unit form are
\begin{equation}
p_n=\frac{H_n}{H_{\mathrm{ref}}},\qquad g_n=\frac{E_n}{H_{\mathrm{ref}}}.
\end{equation}
They trace the per-unit curve $g(p)=E/H_{\max}=s(p)\,p$, which is convex, as confirmed by the non-decreasing secant slopes between the measured points, and passes through the origin, $g(0)=0$, since the data show no idle electricity consumption (Fig.~\ref{fig:curves}c). Working with $g(p)$ rather than with $s(p)$ is what keeps the formulation linear in $H_{\max}$.

Applying the multicut method to the convex point set $(p_n,g_n)$ gives, for each segment $n=1,\dots,N$, a secant with slope $m_n$ and intercept $c_n$ that lower-bounds $E$. The constraint $E\ge H_{\max}\,g(p)$ becomes
\begin{equation}
E\ge H_{\max}(m_np+c_n)=m_n\,p\,H_{\max}+c_nH_{\max},
\end{equation}
and, using $p\,H_{\max}=H$,
\begin{equation}
E_t\ge m_nH_t+c_nH_{\max},\qquad n=1,\dots,N.
\end{equation}
Both $H_t$ and $H_{\max}$ appear linearly, so the LP sizes and dispatches the electrolyzer jointly.

\section{Thermal energy storage}\label{app:tes}

In the linear storage model the charge and discharge power are bounded by a fixed rated power. In a thermal store the power is set by the temperature difference between the bed and the working fluid: as the bed discharges it cools and the extractable power falls towards zero as the store empties, and symmetrically the charge power falls towards zero as it fills. We capture this with a state-of-charge-dependent power limit, linearized with the same per-unit multicut technique.

Let $P_t$ be the charge or discharge power, $S_t$ the stored energy, $E_{\max}$ the installed energy capacity and $P_{\max}$ the installed power capacity. The maximum power is a function of the normalized state of charge $S/E_{\max}$,
\begin{equation}
P\le P_{\max}\,\varphi\!\left(\frac{S}{E_{\max}}\right),\qquad \varphi\in[0,1].
\end{equation}
For discharge, $\varphi$ is concave and rises from $\varphi(0)=0$ (no power when empty) to $\varphi(1)=1$; for charge it decreases from $\varphi(0)=1$ to $\varphi(1)=0$ (no power when full) (Fig.~\ref{fig:curves}e). The curve is supplied either directly as measured points or derived from heat-exchanger parameters (bed and fluid temperatures, mass flow, heat-transfer area and coefficient).

The measured points $(S_n,P_n)$ are normalized against the rated energy $E_{\mathrm{ref}}$ and power $P_{\mathrm{ref}}$ of the reference device, so that the fitted capability curve is independent of the built size. On each segment the curve is replaced by its secant, $\varphi\approx M_n\,S/E_{\max}+C_n$, with slope $M_n$ and intercept $C_n$, giving
\begin{equation}
P\le P_{\max}\left(M_n\frac{S}{E_{\max}}+C_n\right)=M_n\frac{P_{\max}}{E_{\max}}\,S+C_nP_{\max}.
\end{equation}
The term $M_n(P_{\max}/E_{\max})S$ is bilinear in the decision variables.

The coupling
\begin{equation}
E_{\max}=\frac{E_{\mathrm{ref}}}{P_{\mathrm{ref}}}\,P_{\max}
\end{equation}
ties the installed energy and power capacities to the duration of the reference device, so that the capability curve scales consistently as the store is built larger or smaller. The TES duration is fixed at 7~h in both the linear and the nonlinear formulation. It fixes the ratio $P_{\max}/E_{\max}=P_{\mathrm{ref}}/E_{\mathrm{ref}}$ to a constant, which removes the bilinearity and leaves one linear cut per segment,
\begin{equation}
P_t\le m_nS_t+c_nE_{\max},\qquad m_n=M_n\frac{P_{\mathrm{ref}}}{E_{\mathrm{ref}}},\quad c_n=C_n\frac{P_{\mathrm{ref}}}{E_{\mathrm{ref}}},\qquad n=1,\dots,N,
\end{equation}
where $C_nP_{\max}=C_n(P_{\mathrm{ref}}/E_{\mathrm{ref}})E_{\max}$ has been used. The stored energy $S_t$ and the capacities $E_{\max}$ and $P_{\max}$ now appear linearly, so the LP sizes and dispatches the store jointly.

This is the mirror of the natural gas and electrolyzer cases. There the operating curve was convex and bounded a consumption from below, so the binding cut was the one with the highest value at the operating point. Here the capability curve is concave and bounds the power from above, so all $N$ inequalities hold simultaneously and $P_t$ is automatically capped by the smallest cut, which is the segment valid at the current state of charge. No segment-selection logic is required.

\section{Lithium-ion batteries}\label{app:li}

Two effects are added to the linear storage model, capacity fade and a charge limit. We reformulated the nonlinear characteristics through a change of variables and a first order approximation, so no multicut is needed. Let $c_t$ and $d_t$ be the charge and discharge power, $\varepsilon_c,\varepsilon_d$ the efficiencies, $s_t$ the stored energy, $S$ the installed nominal energy capacity and $\Delta t$ the time step. The state of charge evolves as $s_t=s_{t-1}+\varepsilon_c c_t\Delta t-d_t\Delta t/\varepsilon_d$ and the throughput is $q_t=\varepsilon_c c_t\Delta t+d_t\Delta t/\varepsilon_d$.

\paragraph{Available capacity.} Capacity fades with throughput and with calendar time,
\begin{equation}
a_t=a_{t-1}-\alpha_{\mathrm{fade}}\,q_t-\alpha_{\mathrm{age}}\,\Delta t\,S,\qquad 0\le s_t\le a_t\le S,
\end{equation}
with $\alpha_{\mathrm{fade}}\approx5\times10^{-5}$ MWh per MWh of throughput and $\alpha_{\mathrm{age}}\approx1.14\times10^{-6}\,\mathrm{h^{-1}}$ (about 1\% per year). The model is solved on representative periods much shorter than the battery life, so the initial capacity is not known. The fade within one period, $\Delta A=a_1-a_T$, is extrapolated to the battery's age, treating the period as repeated back to back:
\begin{equation}
a_0=S-\frac{\mathrm{age}}{H}\,\Delta A,\qquad H=\sum_{t=1}^{T}\Delta t,
\end{equation}
and, when no age is given, a mid-life battery is assumed, $a_0=S-L\,\Delta A/(2H)$, with $L$ the economic lifetime. Because $\Delta A$ depends on the dispatch, heavier cycling lowers the capacity available throughout the period, which gives the optimizer a degradation cost.

\paragraph{Fast-charge limit.} A charge-stress state $h_t$ accumulates with charging and relaxes with time constant $\tau$:
\begin{equation}
h_t=\kappa\,h_{t-1}+\varepsilon_c c_t\,\tau(1-\kappa),\qquad \kappa=e^{-\Delta t/\tau},\qquad 0\le h_t\le f\,a_t,
\end{equation}
made cyclic over the representative period. Once $h_t$ reaches $f a_t$ no further charging is possible until the stress has relaxed. Representative starting values are $\tau=1$~h and $f=0.15$.

\section{Hydropower}\label{app:hydro}

Two deviations from the constant-power, constant-efficiency assumption of the linear hydro reservoir are considered. First, the maximum turbine power depends on the hydraulic head and therefore on the reservoir state of charge. Second, the turbine efficiency may vary with discharge. The first is included as a linear extension. The second is harder to represent: a physically realistic load-dependent efficiency is non-convex and cannot be captured within an LP, and the restricted convex sub-case investigated here is retained only as an experimental option.

\paragraph{Head dependence (included).} Let $P_t$ be the electrical discharge power, $S_t$ the reservoir state of charge, $E_{\max}$ the installed reservoir energy capacity and $P_{\max}$ the turbine discharge capacity. For a given turbine and flow, power is proportional to the available head, so as the reservoir is drawn down the maximum attainable power can decrease. A simple normalized approximation, linear in the state of charge, is used:
\begin{equation}
\varphi_h(x)=r+(1-r)\,x,\qquad x=\frac{S_t}{E_{\max}},\qquad \varphi_h(0)=r,\quad \varphi_h(1)=1,
\end{equation}
where $r\in[0,1]$ is the fraction of the maximum discharge power available at the minimum operating reservoir level. We used $r=0.9$ as a mild, high-head assumption: a completely drawn-down reservoir retains 90\% of the maximum discharge capability and a full reservoir permits 100\%. The value is illustrative rather than calibrated to a specific ERCOT plant (Fig.~\ref{fig:curves}f). The discharge constraint is
\begin{equation}
P_t\le P_{\max}\left[r+(1-r)\frac{S_t}{E_{\max}}\right].
\end{equation}
If $P_{\max}$ and $E_{\max}$ are independent decision variables the product $P_{\max}S_t/E_{\max}$ is bilinear. We used the same energy-to-power coupling as for thermal storage,
\begin{equation}
E_{\max}=d\,P_{\max},
\end{equation}
where $d$ is the design duration of the plant in hours. Substituting $P_{\max}=E_{\max}/d$ gives
\begin{equation}
P_t\le\frac{1-r}{d}\,S_t+\frac{r}{d}\,E_{\max},
\end{equation}
which is linear in the existing storage-level and capacity variables. It is implemented through the existing storage discharge-capability mechanism, without a new decision variable or a binary segment-selection variable.

\paragraph{Load-dependent efficiency (experimental, not used in the results).} With load-dependent efficiency $\varepsilon(P)$ the reservoir withdrawal is $G(P)=P/\varepsilon(P)=P+L(P)$, with loss $L(P)=P\,(1/\varepsilon(P)-1)$. The loss was represented by a dedicated loss flow with multicut lower bounds
\begin{equation}
L_t\ge m_nP_t+c_nP_{\max},\qquad n=1,\dots,N,
\end{equation}
and the reservoir balance $S_{t+1}=S_t+I_t-P_t-L_t-W_t$ accounts for inflow $I_t$ and other withdrawals $W_t$. This remains linear only if $G$ is convex. For any convex $G$ with $G(0)=0$ the average withdrawal $1/\varepsilon(P)$ is non-decreasing in $P$, so the formulation can represent the high-load efficiency droop but not the rise from low load to an interior best-efficiency point, which would require a non-convex formulation with mixed-integer segment selection. Only the convex droop was therefore implemented and evaluated experimentally.

\section{Dispatch metrics}\label{app:metrics}
Let $T$ be the number of hourly time steps in the year. All metrics are computed over the full year.

To compare the dispatch of storage between formulations, let $x^{\mathrm{lin}}_t$ and $x^{\mathrm{nl}}_t$ be the net power of a technology in hour $t$ in the linear and the nonlinear formulation, summed over all zones. For storage, the net power is the discharge power minus the charge power. The normalized root-mean-square error is
\begin{equation}
\mathrm{NRMSE}=\frac{\sqrt{\dfrac{1}{T}\sum_{t=1}^{T}\bigl(x^{\mathrm{nl}}_t-x^{\mathrm{lin}}_t\bigr)^2}}{\dfrac{1}{T}\sum_{t=1}^{T}\bigl|x^{\mathrm{lin}}_t\bigr|},
\end{equation}
the root-mean-square difference between the two profiles divided by the mean absolute dispatch of the linear formulation. The Pearson correlation is
\begin{equation}
r=\frac{\sum_{t=1}^{T}\bigl(x^{\mathrm{lin}}_t-\mu^{\mathrm{lin}}\bigr)\bigl(x^{\mathrm{nl}}_t-\mu^{\mathrm{nl}}\bigr)}{\sqrt{\sum_{t=1}^{T}\bigl(x^{\mathrm{lin}}_t-\mu^{\mathrm{lin}}\bigr)^2\,\sum_{t=1}^{T}\bigl(x^{\mathrm{nl}}_t-\mu^{\mathrm{nl}}\bigr)^2}},\qquad \mu^{\bullet}=\frac{1}{T}\sum_{t=1}^{T}x^{\bullet}_t.
\end{equation}

To quantify how flat the natural gas dispatch is, we compute the root-mean-square deviation of the hourly output from its moving average,
\begin{equation}
\sigma_X=\sqrt{\frac{1}{T}\sum_{t=1}^{T}\bigl(x_t-\bar{x}_t^{X}\bigr)^2},\qquad \bar{x}_t^{X}=\operatorname{mean}\{x_y:\ y=t-X,\dots,t+X\},
\end{equation}
where $x_t$ is the electricity output of natural gas in hour $t$, summed over all zones. The moving average $\bar{x}_t^{X}$ is the output averaged over the $X$ hours before and after hour $t$, so it follows the slow variation of the output, and $\sigma_X$ is the typical size of the faster variations around it in GW. A constant output gives $\sigma_X=0$, and the more the output follows fast changes in demand, the larger $\sigma_X$. The window is truncated at the beginning and the end of the year. We used $X=3$, 6 and 12~hours, that is, windows of 7, 13 and 25 hours centered on each hour. At the 50\% cap without NG-CCS, $\sigma_X$ is 2.03, 3.73 and 4.47~GW for the linear formulation and 1.73, 3.01 and 4.01~GW for the fully nonlinear formulation.

\section{Additional results}\label{app:results}

\subsection{Relaxed and integer unit commitment}\label{app:uc}

\begin{figure}[pos=H]\centering
\includegraphics[width=\linewidth]{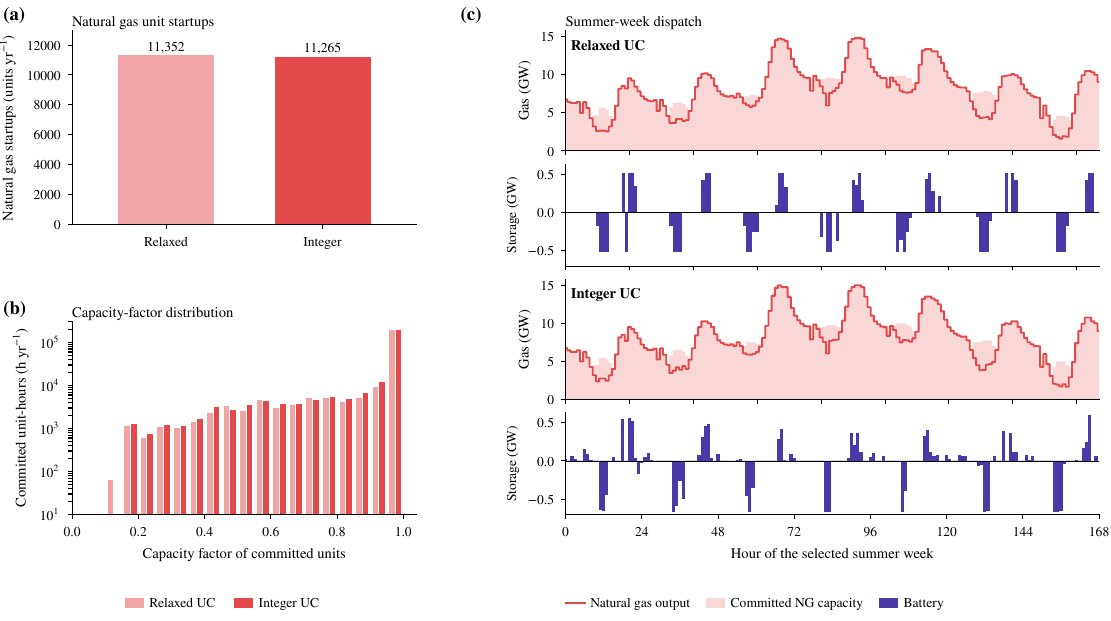}
\caption{Relaxed and integer unit commitment in the single-zone Massachusetts test case, with the load-dependent natural gas heat rate in both. (a) Annual natural gas unit startups. (b) Distribution of the capacity factor of committed units. (c) Natural gas output, committed capacity and battery power over a summer week, for the relaxed (top) and integer (bottom) formulation.}\label{fig:uc}
\end{figure}

To test the effect of relaxing the unit commitment, we compared the relaxed formulation with an integer formulation in a smaller test case: a single-zone model of Massachusetts with natural gas, solar and batteries, and the load-dependent heat rate for natural gas. The gas fleet is represented by about 61 identical 250~MW units. In the integer case, committed units, startups, shutdowns and hot starts are integer variables. Figure~\ref{fig:uc} shows that the natural gas operation is almost unchanged.

\subsection{System dispatch in a representative week}

\begin{figure}[pos=H]\centering
\includegraphics[width=\linewidth]{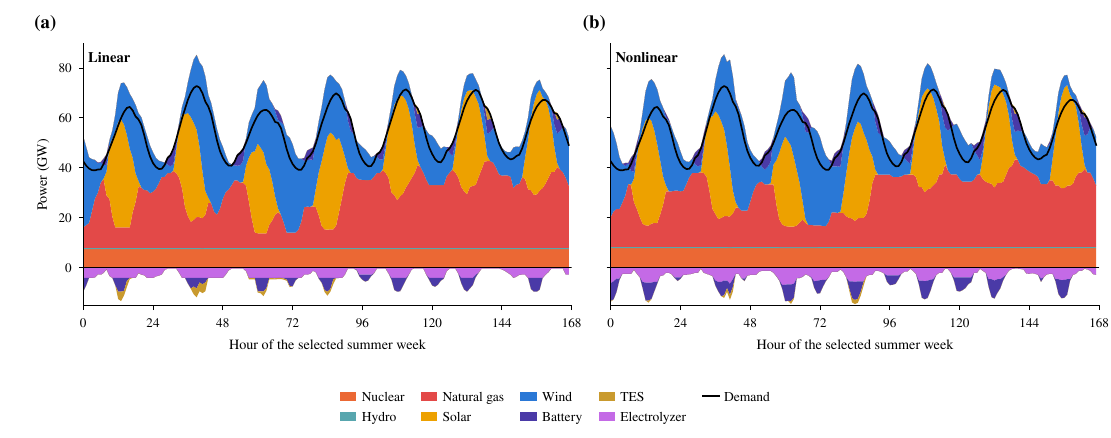}
\caption{Electricity dispatch over a summer week at the 50\% cap without NG-CCS. (a) Linear and (b) fully nonlinear formulation.}\label{fig:sysdisp}
\end{figure}

Figure~\ref{fig:sysdisp} shows the electricity dispatch of all technologies over the same summer week as in Fig.~\ref{fig:ngop}c, for the linear and the fully nonlinear formulations at the 50\% cap without NG-CCS. The main-text figure isolates natural gas and storage, whereas here the dispatch of all technologies and the electrolyzer consumption are shown together with demand. Nuclear and hydro are essentially constant, and solar and wind follow the same availability in both cases. The differences are in natural gas, storage and the electrolyzer. In the nonlinear case natural gas output varies less from hour to hour, the electrolyzer consumes more electricity, and the battery charges and discharges more, while TES operates less, consistent with the capacity shifts in Fig.~\ref{fig:capacity}.

\subsection{Results with NG-CCS}

\begin{figure}[pos=H]\centering
\includegraphics[width=\linewidth]{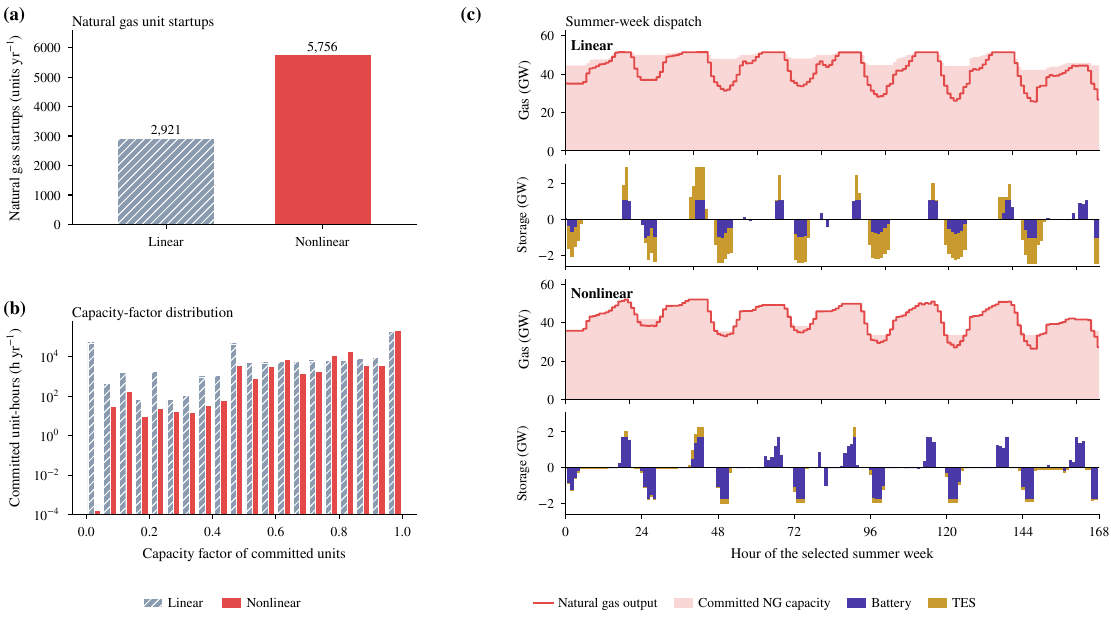}
\caption{Natural gas operation with NG-CCS for the linear and nonlinear formulations.}\label{fig:ccs_ng_operation}
\end{figure}

\begin{figure}[pos=H]\centering
\includegraphics[width=\linewidth]{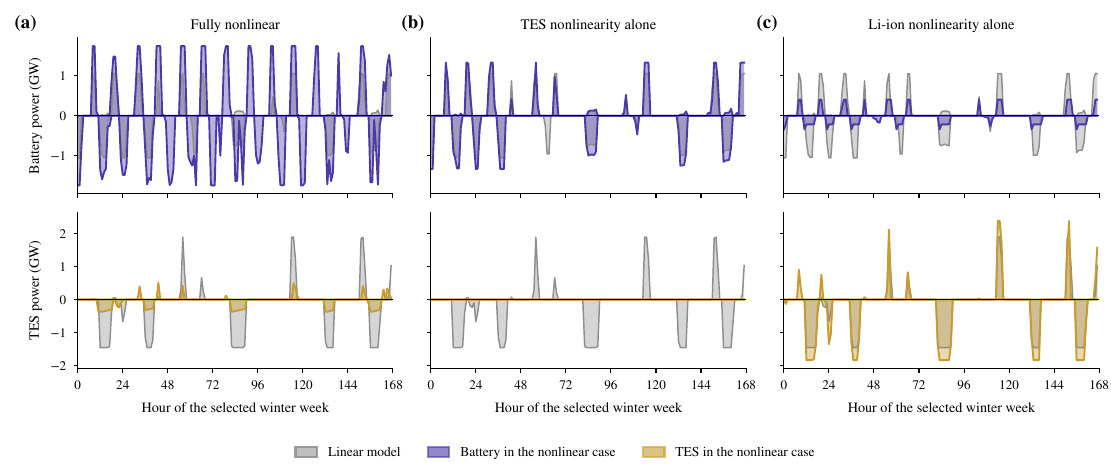}
\caption{Battery and TES operation over a winter week with NG-CCS for the linear and nonlinear formulations.}\label{fig:ccs_battery_tes}
\end{figure}

\begin{figure}[pos=H]\centering
\includegraphics[width=\linewidth]{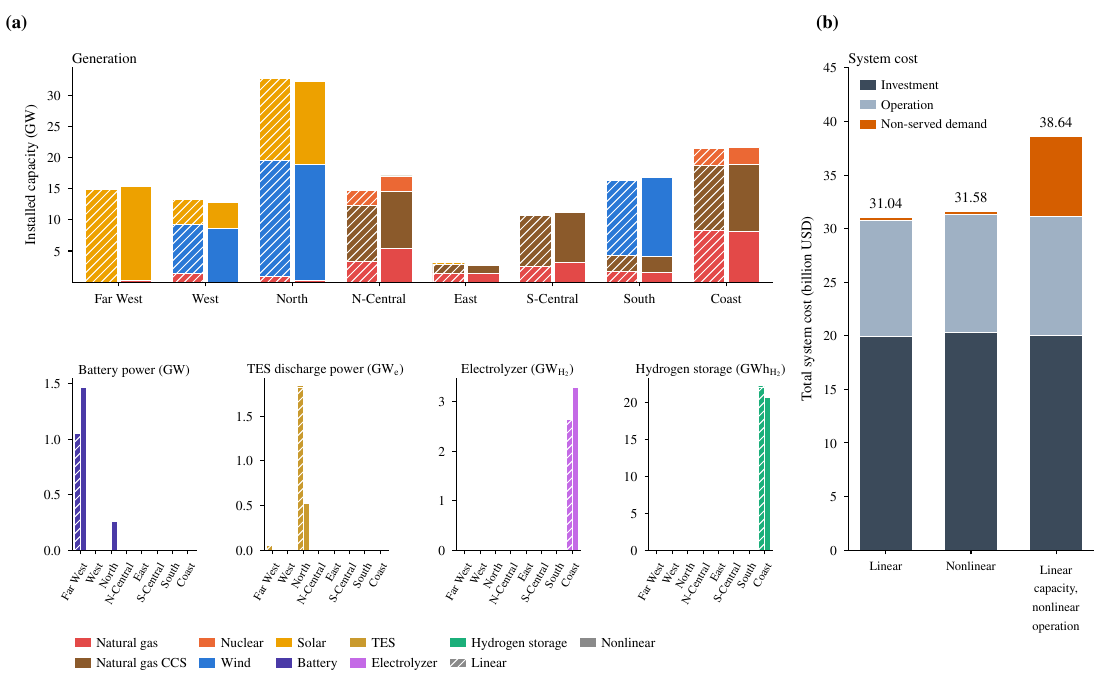}
\caption{Installed capacity and total system cost with NG-CCS for the linear and nonlinear formulations.}\label{fig:ccs_capacity_cost}
\end{figure}

Figures~\ref{fig:ccs_ng_operation}--\ref{fig:ccs_capacity_cost} show the natural gas operation, the battery and TES operation and the installed capacity and system cost of the NG-CCS cases, corresponding to the results without NG-CCS in the main text.

\subsection{Computation time in the other system configurations}

\begin{figure}[pos=H]\centering
\includegraphics[width=\linewidth]{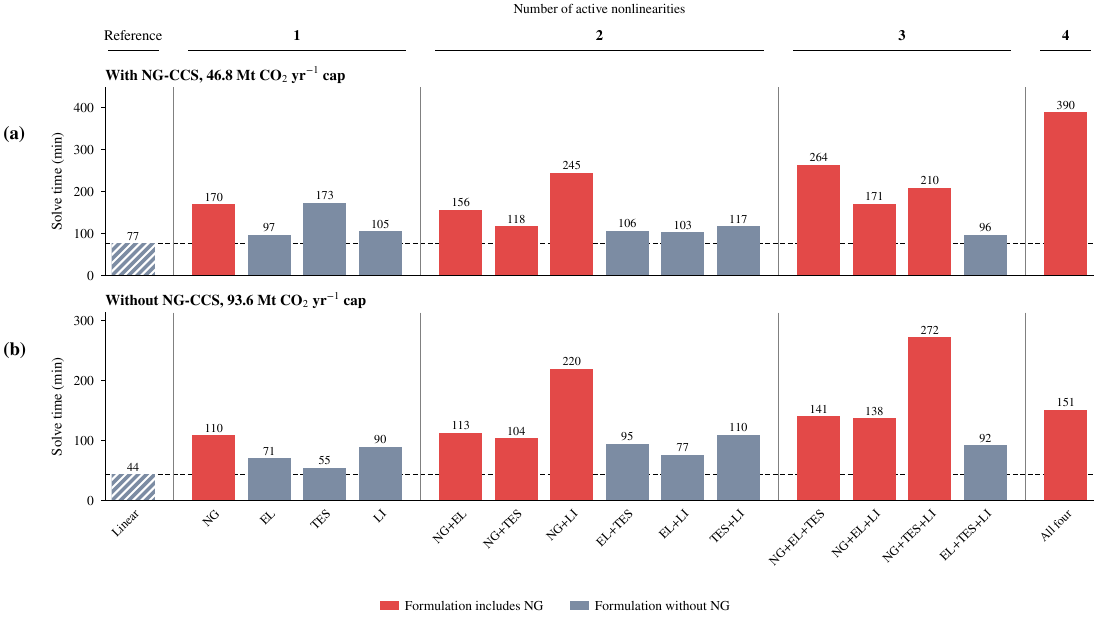}
\caption{Solve time (minutes) of the combinations of nonlinearities in two system configurations: (a) 50\% cap (46.8~Mt~CO$_2$ per year) with NG-CCS and (b) 100\% cap (93.6~Mt~CO$_2$ per year) without NG-CCS. The dashed line is the linear reference. Red marks formulations that include natural gas. NG: natural gas; EL: electrolyzer; TES: thermal energy storage; LI: Li-ion.}\label{fig:timesup}
\end{figure}

Figure~\ref{fig:timesup} shows the solve time of all combinations of nonlinearities in the two other configurations investigated, the 50\% cap with NG-CCS and the 100\% cap without NG-CCS. The pattern of the main text holds: the combinations with natural gas and lithium-ion are among the slowest, and the time does not grow with the number of nonlinearities. In the configuration with NG-CCS the linear reference takes 77~min, natural gas with lithium-ion 245~min and the fully nonlinear model 390~min. Without NG-CCS at the 100\% cap the reference takes 44~min, natural gas with lithium-ion 220~min and natural gas with TES and lithium-ion 272~min, while the fully nonlinear model takes 151~min. The times exclude model build time and were measured on a shared node.

%% file: References.bib
@misc{gurobi,
  author = {{Gurobi Optimization, LLC}},
  title  = {{Gurobi Optimizer Reference Manual}},
  year   = {2026},
  url    = {https://www.gurobi.com}
}

@software{macroenergy_v2-0,
author = {Macdonald, Ruaridh and Pecci, Filippo and Bonaldo, Luca and Law, Jun Wen and Weng, Yu and De Bella, Alice and Li, Anna X. and Vuppanapalli, Chaitanya and Cole, David and Dimanchev, Emil and Luo, Hongxi and Langlieb, Jonah and Kaloo, Kaushal and Atouife, Mohamed and Lyu, Ruike and Chakrabarti, Sambuddha and Wang, Lillian and Mallapragada, Dharik and Jenkins, Jesse},
month = apr,
title = {{MacroEnergy.jl}},
url = {https://github.com/macroenergy/MacroEnergy.jl},
version = {0.2.0},
year = {2026}
}

@misc{macdonald_macroenergyjl_2025,
	title = {{MacroEnergy}.jl: {A} large-scale multi-sector energy system framework},
	shorttitle = {{MacroEnergy}.jl},
	url = {http://arxiv.org/abs/2510.21943},
	doi = {10.48550/arXiv.2510.21943},
	language = {en},
	urldate = {2026-11-07},
	publisher = {arXiv},
	author = {Macdonald, Ruaridh and Pecci, Filippo and Bonaldo, Luca and Law, Jun Wen and Weng, Yu and Mallapragada, Dharik and Jenkins, Jesse},
	month = oct,
	year = {2025},
	note = {arXiv:2510.21943 [physics.soc-ph]},
}

@article{glista_zonal_2027,
	title = {From zonal to nodal capacity expansion planning: {Spatial} aggregation impacts on a realistic test-case},
	volume = {262},
	issn = {03787796},
	shorttitle = {From zonal to nodal capacity expansion planning},
	url = {https://linkinghub.elsevier.com/retrieve/pii/S0378779626009545},
	doi = {10.1016/j.epsr.2026.113661},
	language = {en},
	urldate = {2026-11-07},
	journal = {Electric Power Systems Research},
	author = {Glista, Elizabeth and Knueven, Bernard and Watson, Jean-Paul},
	month = jan,
	year = {2027},
	pages = {113661},
}

@article{hilbers_importance_2019,
	title = {Importance subsampling: improving power system planning under climate-based uncertainty},
	volume = {251},
	issn = {03062619},
	shorttitle = {Importance subsampling},
	url = {https://linkinghub.elsevier.com/retrieve/pii/S0306261919307639},
	doi = {10.1016/j.apenergy.2019.04.110},
	language = {en},
	urldate = {2026-11-07},
	journal = {Applied Energy},
	author = {Hilbers, Adriaan P. and Brayshaw, David J. and Gandy, Axel},
	month = oct,
	year = {2019},
	pages = {113114},
}

@article{ruggles_planning_2024,
	title = {Planning reliable wind- and solar-based electricity systems},
	volume = {15},
	issn = {26667924},
	url = {https://linkinghub.elsevier.com/retrieve/pii/S2666792424000234},
	doi = {10.1016/j.adapen.2024.100185},
	language = {en},
	urldate = {2026-11-07},
	journal = {Advances in Applied Energy},
	author = {Ruggles, Tyler H. and Virgüez, Edgar and Reich, Natasha and Dowling, Jacqueline and Bloomfield, Hannah and Antonini, Enrico G.A. and Davis, Steven J. and Lewis, Nathan S. and Caldeira, Ken},
	month = sep,
	year = {2024},
	pages = {100185},
}

@article{levin_high_2024,
	title = {High temporal resolution generation expansion planning for the clean energy transition},
	volume = {5},
	issn = {2667095X},
	url = {https://linkinghub.elsevier.com/retrieve/pii/S2667095X23000284},
	doi = {10.1016/j.rset.2023.100072},
	language = {en},
	urldate = {2026-11-07},
	journal = {Renewable and Sustainable Energy Transition},
	author = {Levin, Todd and Blaisdell-Pijuan, Paris L. and Kwon, Jonghwan and Mann, W. Neal},
	month = aug,
	year = {2024},
	pages = {100072},
}

@article{alvarez_assessment_2018,
	title = {Assessment of methane emissions from the {U}.{S}. oil and gas supply chain},
	volume = {361},
	url = {https://www.science.org/doi/10.1126/science.aar7204},
	doi = {10.1126/science.aar7204},
	number = {6398},
	urldate = {2026-09-09},
	journal = {Science},
	publisher = {American Association for the Advancement of Science},
	author = {Alvarez, Ramón A. and Zavala-Araiza, Daniel and Lyon, David R. and Allen, David T. and Barkley, Zachary R. and Brandt, Adam R. and Davis, Kenneth J. and Herndon, Scott C. and Jacob, Daniel J. and Karion, Anna and Kort, Eric A. and Lamb, Brian K. and Lauvaux, Thomas and Maasakkers, Joannes D. and Marchese, Anthony J. and Omara, Mark and Pacala, Stephen W. and Peischl, Jeff and Robinson, Allen L. and Shepson, Paul B. and Sweeney, Colm and Townsend-Small, Amy and Wofsy, Steven C. and Hamburg, Steven P.},
	month = jul,
	year = {2018},
	pages = {186--188},
}

@article{hersbach_flexible_2025,
	title = {Flexible operation and fugitive methane emissions limit the potential of power plant carbon capture and storage},
	volume = {38},
	issn = {10406190},
	url = {https://linkinghub.elsevier.com/retrieve/pii/S1040619025000399},
	doi = {10.1016/j.tej.2025.107494},
	language = {en},
	number = {3},
	urldate = {2026-09-09},
	journal = {The Electricity Journal},
	author = {Hersbach, Thomas J.P. and Mastrandrea, Michael D. and Wara, Michael W.},
	month = sep,
	year = {2025},
	pages = {107494},
}

@misc{schofield_dynamic_2024,
	title = {Dynamic {Optimization} of {Proton} {Exchange} {Membrane} {Water} {Electrolzyers} {Considering} {Usage}-{Based} {Degradation}},
	author = {Schofield, Landon and Paren, Benjamin and Macdonald, Ruaridh and Shao-Horn, Yang and Mallapragada, Dharik},
	year = {2024},
    howpublished = {arXiv preprint arXiv:2405.06766},
	doi = {10.48550/arXiv.2405.06766},
}

@misc{tehranchi_pypsa-usa_2026,
	title = {{PyPSA}-{USA}: {An} {Open}-{Source} {Energy} {System} {Optimization} {Model} for the {United} {States}},
	copyright = {MIT},
	shorttitle = {{PyPSA}-{USA}},
	url = {https://github.com/PyPSA/pypsa-usa},
	urldate = {2026-09-09},
	author = {Tehranchi, Kamran and Barnes, Trevor and Frysztacki, Martha and Hofmann, Fabian and Azevedo, Inês L.},
	month = sep,
	year = {2026},
	doi = {10.5281/zenodo.10815964},
}

@article{bzovsky_modeling_2024,
	title = {Modeling of a {PEM} {Electrolyzer} {Operating} at {Part} {Load} {Conditions} for {Dynamic} {Simulation} in {DWSIM}},
	volume = {68},
	copyright = {Copyright (c) 2024 Periodica Polytechnica Chemical Engineering},
	issn = {1587-3765},
	url = {https://pp5.omikk.bme.hu/ch/article/view/38170},
	doi = {10.3311/PPch.38170},
	language = {en},
	number = {4},
	urldate = {2026-09-08},
	journal = {Periodica Polytechnica Chemical Engineering},
	author = {Bzovsky, Igor and Kudriavtsev, Serhii},
	month = nov,
	year = {2024},
	pages = {655--664},
}

@article{liu_simulation_2018,
	title = {Simulation and optimization of a combined cycle gas turbine power plant for part-load operation},
	volume = {131},
	issn = {02638762},
	url = {https://linkinghub.elsevier.com/retrieve/pii/S0263876217306731},
	doi = {10.1016/j.cherd.2017.12.009},
	language = {en},
	urldate = {2026-09-08},
	journal = {Chemical Engineering Research and Design},
	author = {Liu, Zuming and Karimi, I.A.},
	month = mar,
	year = {2018},
	pages = {29--40},
}

@article{ali_motamed_part-load_2024,
	title = {Part-load thermal efficiency enhancement in gas turbine combined cycles by exhaust gas recirculation},
	volume = {244},
	issn = {13594311},
	url = {https://linkinghub.elsevier.com/retrieve/pii/S1359431124003843},
	doi = {10.1016/j.applthermaleng.2024.122716},
	language = {en},
	urldate = {2026-09-08},
	journal = {Applied Thermal Engineering},
	author = {Ali Motamed, Mohammad and Genrup, Magnus and Nord, Lars O.},
	month = may,
	year = {2024},
	pages = {122716},
}

@article{gacitua_comprehensive_2018,
	title = {A comprehensive review on expansion planning: {Models} and tools for energy policy analysis},
	volume = {98},
	issn = {13640321},
	shorttitle = {A comprehensive review on expansion planning},
	url = {https://linkinghub.elsevier.com/retrieve/pii/S1364032118306269},
	doi = {10.1016/j.rser.2018.08.043},
	language = {en},
	urldate = {2026-09-07},
	journal = {Renewable and Sustainable Energy Reviews},
	author = {Gacitua, L. and Gallegos, P. and Henriquez-Auba, R. and Lorca, {\'A}. and Negrete-Pincetic, M. and Olivares, D. and Valenzuela, A. and Wenzel, G.},
	month = dec,
	year = {2018},
	pages = {346--360},
}

@article{levin_energy_2023,
	title = {Energy storage solutions to decarbonize electricity through enhanced capacity expansion modelling},
	volume = {8},
	copyright = {2023 Springer Nature Limited},
	issn = {2058-7546},
	url = {https://www.nature.com/articles/s41560-023-01340-6},
	doi = {10.1038/s41560-023-01340-6},
	language = {en},
	number = {11},
	urldate = {2026-09-07},
	journal = {Nature Energy},
	publisher = {Nature Publishing Group},
	author = {Levin, Todd and Bistline, John and Sioshansi, Ramteen and Cole, Wesley J. and Kwon, Jonghwan and Burger, Scott P. and Crabtree, George W. and Jenkins, Jesse D. and O’Neil, Rebecca and Korpås, Magnus and Wogrin, Sonja and Hobbs, Benjamin F. and Rosner, Robert and Srinivasan, Venkat and Botterud, Audun},
	month = nov,
	year = {2023},
	pages = {1199--1208},
}

@article{maakestad_review_2026,
	title = {Review of {Degradation} {Models} of {Battery} {Energy} {Storage} for {Potential} {Integration} into {Unit} {Commitment} {Problems}},
	volume = {19},
	copyright = {http://creativecommons.org/licenses/by/3.0/},
	issn = {1996-1073},
	url = {https://www.mdpi.com/1996-1073/19/6/1425},
	doi = {10.3390/en19061425},
	language = {en},
	number = {6},
	urldate = {2026-09-07},
	journal = {Energies},
	publisher = {Multidisciplinary Digital Publishing Institute},
	author = {Maakestad, Rhianna and Hyder, Farhan and Ramnarase, Gharvin and Yan, Bing},
	month = jan,
	year = {2026},
	pages = {1425},
}

@misc{heo_effects_2024,
	title = {Effects of charging and discharging capabilities on trade-offs between model accuracy and computational efficiency in pumped thermal electricity storage},
	doi = {10.48550/arXiv.2411.07805},
	author = {Heo, Taemin and Macdonald, Ruaridh},
	year = {2024},
    howpublished = {arXiv preprint arXiv:2411.07805},
}

@article{ek_falth_trade-offs_2023,
	title = {Trade-offs between aggregated and turbine-level representations of hydropower in optimization models},
	volume = {183},
	issn = {13640321},
	url = {https://linkinghub.elsevier.com/retrieve/pii/S1364032123002630},
	doi = {10.1016/j.rser.2023.113406},
	language = {en},
	urldate = {2026-09-07},
	journal = {Renewable and Sustainable Energy Reviews},
	author = {Ek Fälth, H. and Mattsson, N. and Reichenberg, L. and Hedenus, F.},
	month = sep,
	year = {2023},
	pages = {113406},
}

@article{heo_decomposition_2025,
	title = {A decomposition algorithm using multiple linear approximations to solve integrated design and scheduling optimization frameworks — case study of nuclear based co-production of electricity and hydrogen},
	volume = {202},
	issn = {00981354},
	url = {https://linkinghub.elsevier.com/retrieve/pii/S0098135425002170},
	doi = {10.1016/j.compchemeng.2025.109213},
	language = {en},
	urldate = {2026-09-07},
	journal = {Computers \& Chemical Engineering},
	author = {Heo, Taemin and Mallapragada, Dharik S. and Macdonald, Ruaridh},
	month = nov,
	year = {2025},
	pages = {109213},
}

@article{orella2020general,
  title={A general technoeconomic model for evaluating emerging electrolytic processes},
  author={Orella, Michael J and Brown, Steven M and Leonard, McLain E and Rom{\'a}n-Leshkov, Yuriy and Brushett, Fikile R},
  journal={Energy Technology},
  volume={8},
  number={11},
  pages={1900994},
  year={2020},
  publisher={Wiley Online Library}
}

@article{schmittinger2008review,
  title={A review of the main parameters influencing long-term performance and durability of PEM fuel cells},
  author={Schmittinger, Wolfgang and Vahidi, Ardalan},
  journal={Journal of power sources},
  volume={180},
  number={1},
  pages={1--14},
  year={2008},
  publisher={Elsevier}
}

@article{weng2027modeling,
  title={Modeling of network constraints in large-scale capacity expansion optimization of power grids},
  author={Weng, Yu and Booth, Lara and Donti, Priya L and Macdonald, Ruaridh},
  journal={Electric Power Systems Research},
  volume={263},
  pages={113779},
  year={2027},
  publisher={Elsevier}
}

@article{booth2026time,
  title={Time to AC-t: When AC-transmission changes capacity expansion planning},
  author={Booth, Lara and Madadkhani, Shiva and Macdonald, Ruaridh and Donti, Priya L},
  journal={arXiv preprint arXiv:2611.04088},
  year={2026}
}

@software{Bonaldo_GenX_2026,
author = {Bonaldo, Luca and Chakrabarti, Sambuddha and Cheng, Fangwei and Ding, Yifu and Jenkins, Jesse and Luo, Qian and Macdonald, Ruaridh and Mallapragada, Dharik and Manocha, Aneesha and Mantegna, Gabe and Morris, Jack and Patankar, Neha and Pecci, Filippo and Schwartz, Aaron and Schwartz, Jacob and Schivley, Greg and Sepulveda, Nestor and Xu, Qingyu},
doi = {10.5281/zenodo.10846070},
month = jan,
title = {{GenX}},
url = {https://github.com/GenXProject/GenX.jl},
version = {0.4.6"},
year = {2026}
}
